\documentclass[aps,physrev,reprint,superscriptaddress,floatfix]{revtex4-2}
\usepackage{graphicx}
\usepackage{placeins}
\usepackage{amssymb,amsmath}
\usepackage{bm}
\usepackage{braket}
\usepackage{url}
\usepackage{color}
\usepackage{txfonts}
\usepackage{hyperref}
\hypersetup{
	colorlinks=true,
	breaklinks=true,
	bookmarksnumbered=true,
	pdftitle={Exact Dynamical Hall Response of a Quantum-Simulated Yang Monopole},
	pdfauthor={Zhenyu Cai and Jinlong Yu},
	urlcolor=blue,
	linkcolor=blue,
	citecolor=blue,
	filecolor=blue
}

\begin{document}

	\title{Exact Dynamical Hall Response of a Quantum-Simulated Yang Monopole}
	\author{Zhenyu Cai}
	\affiliation{
Center for Theoretical Physics and School of Physics and Optoelectronic Engineering, Hainan University,
Haikou 570228, China
}
	\affiliation{Graduate School of China Academy of Engineering Physics, \\ No.10 Xibeiwang East Road, Haidian District, Beijing 100193, China}

	\author{Jinlong Yu}\altaffiliation{Contact author: \href{mailto:jinlong.yu.physics@gmail.com}{jinlong.yu.physics@gmail.com}}
\affiliation{
Center for Theoretical Physics and School of Physics and Optoelectronic Engineering, Hainan University,
Haikou 570228, China
}

	\date{\today}

	\begin{abstract}
		A Yang monopole in five-dimensional parameter space is a point singularity of a non-Abelian \(\mathrm{SU}(2)\) Berry gauge field, characterized by a quantized second Chern number. Its curvature can be probed by the dynamical Hall response, as proposed theoretically by Kolodrubetz [\href{https://doi.org/10.1103/PhysRevLett.117.015301}{Phys. Rev. Lett. \textbf{117}, 015301 (2016)}] and demonstrated experimentally in a four-level atomic quantum simulator by Sugawa \textit{et al.} [\href{https://doi.org/10.1126/science.aam9031}{Science \textbf{360}, 1429 (2018)}].
		These two protocols, however, differ. In the theoretical \emph{instantaneous-eigenstate protocol}, one prepares an instantaneous eigenstate and turns on the parameter sweep smoothly. The local transverse force then yields the Berry curvature in linear response. In the experimental \emph{time-evolved-state protocol}, one prepares a polarized state, abruptly starts a constant-rate sweep, and averages the resulting oscillatory force over the sweep.
		In this work, we derive the exact dynamical Hall response for uniform circular sweeps at constant gap. On a great circle, the two protocols agree in the linear-response limit, and a single calibration factor enables exact reconstruction of three noncommuting non-Abelian Berry curvature matrices beyond linear response. We also derive distinct scaling laws for the estimated second Chern number as detuning shifts the Yang monopole relative to the four-sphere and drives a topological transition. This exact solution shows how dynamical Hall measurements can probe non-Abelian quantum geometry within and beyond linear response, offering an analysis method to extract geometric and topological quantities via quantum dynamics.
	\end{abstract}

	\maketitle

	\section{Introduction}

		Gauge fields describe both fundamental interactions and the geometry of quantum states. Electromagnetism is governed by an Abelian \(U(1)\) gauge field~\cite{Jackson2001}, and Yang--Mills theory extends local gauge invariance to noncommuting transformations~\cite{Yang1954}. In quantum mechanics, a nondegenerate energy level defines an Abelian Berry gauge field in parameter space~\cite{Berry1984,Xiao2010}, while a degenerate level can support a non-Abelian one~\cite{Wilczek1984}. A monopole provides a direct link between local curvature and a global topological invariant. Dirac showed that quantum mechanics permits an isolated magnetic charge whose allowed values obey a quantization condition~\cite{Dirac1931}. The quantized flux defines the first Chern number on a two-sphere enclosing a Dirac monopole~\cite{Xiao2010,Yang1978}. Yang later generalized Dirac's construction to an $\mathrm{SU}(2)$ gauge field in five dimensions, yielding a point singularity whose topological charge is given by the second Chern number on an enclosing four-sphere~\cite{Yang1978}.

		\begin{figure*}[!t]
		 \centering
		 \includegraphics[width=\textwidth]{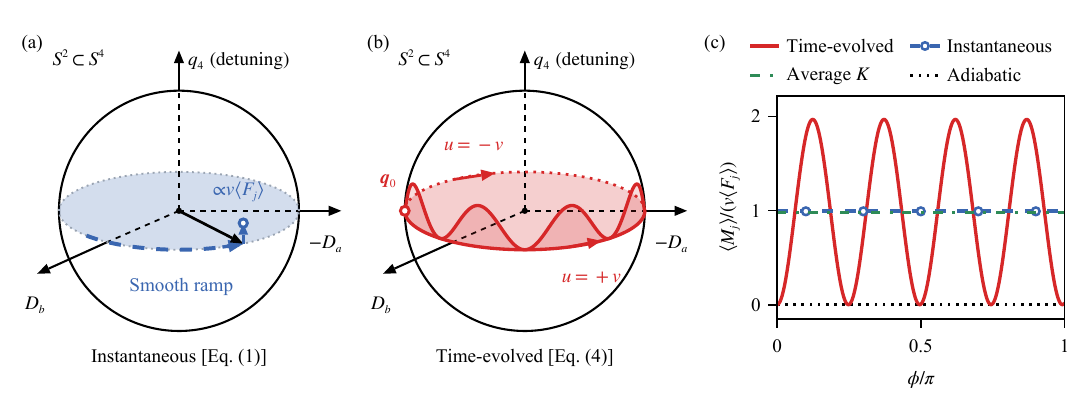}
		 \caption{Two dynamical Hall protocols on the same great circle. In (a) and (b), the coupling operators \(D_a\) and \(D_b\) correspond to the radial direction at \(\mathbf q_0\) and the initial tangent for \(u>0\), respectively [Eq.~\eqref{eq:great_circle}]. These orthogonal directions and the detuning axis \(q_4\) span a three-dimensional subspace that intersects \(S^4\) in the two-sphere \(S^2\) shown. Both sweeps follow its equator (\(q_4=0\)). The vertical excursions illustrate the transverse response. (a) In the instantaneous-eigenstate protocol~\cite{Kolodrubetz2016}, a smooth ramp to speed \(v\) produces a transverse deflection along \(q_4\) at the target angle \(\phi\). (b) In the time-evolved-state protocol~\cite{Seiji2018}, an abrupt start at \(u=\pm v\) excites coherent precession. (c) Normalized transverse force at \(v/\omega_0=0.125\). The constant-speed signal (red solid) oscillates about a level close to the smooth-ramp response (blue dashed, with open circles from numerical evolution). Its half-circle average (green dash-dotted) gives \(K(v,\pi/v)\) [Eq.~\eqref{eq:rate_factor}]. The black dotted line marks the adiabatic background.}
		 \label{fig:protocol_schematic}
		\end{figure*}

		Direct observation of isolated Dirac and Yang monopoles in their original settings remains challenging. Quantum simulators give experimental access to their gauge fields (i.e., Abelian and non-Abelian Berry curvatures)~\cite{Dalibard2011,Cooper2019}. In optical lattices, quench tomography mapped the Berry curvature of a Floquet band~\cite{Fläschner2016}, while Hall drift~\cite{Aidelsburger2015} and circular dichroism~\cite{Asteria2019} revealed band Chern numbers. Yi \textit{et al.} used Bloch-state tomography to reconstruct the quantum geometric tensor of an optical Raman lattice~\cite{Yi2023}. Coupled spins in diamond~\cite{Yu2020} and photoemission from solids~\cite{Kang2025} gave access to the quantum metric as well. Proposals for probing quantum geometry include periodic driving~\cite{Ozawa2018}, non-Abelian spectroscopy and quenches~\cite{Weisbrich2021,Ding2022}, generalized forces in pseudo-Hermitian systems~\cite{Huang2025}, and scanning tunneling microscopy~\cite{Zhang2026}. Synthetic Dirac monopoles were observed in spinor Bose--Einstein condensates~\cite{Ray2014}, and experiments in superconducting circuits~\cite{Schroer2014,Roushan2014} and diamond~\cite{Lee2023} extracted first Chern numbers from Berry curvature measurements. A superconducting qudit~\cite{Tan2021} and a diamond spin~\cite{Chen2022} revealed tensor monopoles, and acoustic metamaterials exposed their boundary states~\cite{Mo2025}. Atomic and photonic pumps probed four-dimensional quantum Hall physics~\cite{Lohse2018,Zilberberg2018}, while a superconducting circuit resolved the fractional second Chern number of a massive Dirac valley~\cite{Zhang2024}. Related theory addresses the second Chern number in real space~\cite{Shiina2025} and Yang monopoles in molecular and non-Hermitian systems~\cite{Song2026,Yang2026}. Microwave experiments detected a chiral zero mode in a Yang monopole metamaterial~\cite{Ma2023}. Using four internal states of a Bose--Einstein condensate, Sugawa \textit{et al.} reconstructed non-Abelian Berry curvature matrices and observed the second Chern numbers of the two doublets change from \(\pm1\) to zero as a four-sphere moved past the Yang monopole~\cite{Seiji2018}. The same platform later enabled measurements of non-Abelian Wilson loops~\cite{Sugawa2021}.

		The dynamical Hall response relates Berry curvature to the transverse force induced by a parameter sweep [Fig.~\ref{fig:protocol_schematic}(a)]. For a slow sweep of \(\lambda_\nu\) at velocity \(v_\nu=\dot\lambda_\nu\), starting from an instantaneous eigenstate with initial transients suppressed, adiabatic perturbation theory gives~\cite{Rigolin2010,Gritsev2012,Kolodrubetz2016}
		\begin{equation}\label{Mmu}
			\langle M_{\mu}\rangle
			\equiv \langle -\partial_{\mu}H/\hbar\rangle
			\simeq M_{\mu}^{(0)}+v_{\nu}\langle F_{\mu\nu}\rangle_{\rm ad},
		\end{equation}
		where \(\partial_\mu=\partial/\partial\lambda_\mu\) and \(M_\mu^{(0)}\) is the adiabatic background. The generalized force is measured in the evolving state. Its slope at zero velocity gives the expectation of the curvature matrix \(F_{\mu\nu}\) in the state transported adiabatically within the doublet. In the \emph{instantaneous-eigenstate protocol} of Kolodrubetz~\cite{Kolodrubetz2016}, a smooth ramp from rest suppresses coherent transients~\cite{Gritsev2012,Ding2024}. The deflection along \(q_4\) at the target angle \(\phi\) then probes the local curvature.

		Sugawa \textit{et al.} probed the same force with a different drive and readout~\cite{Seiji2018}. In their \emph{time-evolved-state protocol}, each of four initial states in the doublet undergoes a half-circle sweep at constant angular velocity \(\pm v\) [Fig.~\ref{fig:protocol_schematic}(b)]. The abrupt start of the sweep excites coherent precession between the doublets. Even though the adiabatic curvature expectation is constant along this great circle, the force oscillates [red curve in Fig.~\ref{fig:protocol_schematic}(c)]. The experiment uses the half-circle average (green) in place of the smooth-ramp endpoint value (blue). For slow sweeps the oscillations largely cancel [Figs.~S2 and S3 of Ref.~\cite{Seiji2018}], and the two forces agree to first order in \(v\).

		At finite speed, the local relation in Eq.~\eqref{Mmu} does not determine the sweep average. Coherent precession already affects the response of a driven two-level system~\cite{Bleu2018,Cangemi2019}. For a degenerate doublet, how does non-Abelian quantum geometry survive nonadiabatic evolution? Do transitions between doublets rescale the curvature matrices by a common factor, or can they change their relative orientations?

		We answer these questions by deriving exact solutions to the quantum dynamics of a four-level system encoding the Yang monopole in parameter space. In Sec.~\ref{sec:model} we solve the dynamics on a zero-detuning great circle. All initial superpositions in the ground doublet yield the same excited-state population. Interference between the doublets nevertheless makes the transverse force sensitive to the initial state. In Sec.~\ref{sec:great_circle} we show how three conserved operators enforce a common calibration for three transverse forces. Repeating a single trajectory with different preparations and readouts then recovers three noncommuting curvature matrices at finite speed.

		Section~\ref{sec:displaced} asks how this local response enters a measurement of the second Chern number. On a displaced four-sphere, an exact solution for each latitude identifies the contribution lost near the smallest gap. We also derive distinct scaling laws for the estimated second Chern number as a function of the driving velocity when varying the detuning. Comparison with the experimental meridian sweeps~\cite{Seiji2018} in Appendix~\ref{app:sugawa_fig6b} shows how the path and the choice of readout affect the width of the measured topological transition.

	\section{Exact Hall dynamics on a great circle}
	\label{sec:model}

	For five controls \(\mathbf q=(q_1,\ldots,q_5)\) in angular-frequency units, the four-level Hamiltonian of Ref.~\cite{Seiji2018} reads
	\begin{equation}\label{eq:H4}
	 H(\mathbf q)=-\frac{\hbar}{2}\sum_{i=1}^{5} q_i\Gamma_i,
	 \qquad \{\Gamma_i,\Gamma_j\}=2\delta_{ij}I_4.
	\end{equation}
	Each control \(q_i\) couples to a \(4\times4\) Hermitian Dirac matrix \(\Gamma_i\). In the bare-state basis, we use
	\begin{align*}
	 \Gamma_1&=\sigma_y\otimes\sigma_y, &
	 \Gamma_2&=I_2\otimes\sigma_x, \\
	 \Gamma_3&=-\sigma_z\otimes\sigma_y, &
	 \Gamma_4&=I_2\otimes\sigma_z, \\
	 \Gamma_5&=\sigma_x\otimes\sigma_y,
	\end{align*}
	where \(\sigma_{x,y,z}\) are the Pauli matrices and \(I_n\) is the \(n\times n\) identity. Since \(H^2=(\hbar^2/4)|\mathbf q|^2 I_4\) and \(\operatorname{tr}H=0\), the two doublets have energies \(\pm\hbar|\mathbf q|/2\). The antiunitary time-reversal operator \(\mathcal T=(\sigma_y\otimes I_2)\mathcal K\), with \(\mathcal K\) denoting complex conjugation, commutes with every \(\Gamma_i\) and satisfies \(\mathcal T^2=-I_4\). This symmetry protects the Kramers degeneracy of each doublet.

	In the atomic realization~\cite{Seiji2018}, radio-frequency and microwave fields cyclically couple four \({}^{87}\mathrm{Rb}\) hyperfine states with \((F,m_F)=(1,0),(1,-1),(2,0),(2,1)\). We parameterize a four-sphere of radius \(\omega_0\) displaced by \(\delta\omega_0\) along the detuning axis \(q_4\)~\footnote{Equation~\eqref{eq:hyperspherical_map} below offsets the sphere along \(q_4\), perpendicular to the phase-sweep planes. In Fig.~6 of Ref.~\cite{Seiji2018}, the offset is along \(\mathbf q_0\propto(-1,-1,0,0,0)\) and lies in the plane of the actual sweep [their Eq.~(S.21)]. Section~\ref{sec:detuned_response} describes the relation between the two geometries, and Appendix~\ref{app:sugawa_fig6b} treats the experimental path.} in hyperspherical angles \((\theta_1,\theta_2,\phi_1,\phi_2)\) as
	\begin{align}
	 q_1 &= -\omega_0\sin\theta_1\sin\theta_2\cos\phi_B, \nonumber\\
	 q_2 &= -\omega_0\sin\theta_1\cos\theta_2\cos\phi_A, \nonumber\\
	 q_3 &= -\omega_0\sin\theta_1\cos\theta_2\sin\phi_A, \nonumber\\
	 q_4 &= \omega_0(\cos\theta_1+\delta), \nonumber\\
	 q_5 &= -\omega_0\sin\theta_1\sin\theta_2\sin\phi_B,
	 \label{eq:hyperspherical_map}
	\end{align}
	where \(\theta_1\in[0,\pi]\), \(\theta_2\in[0,\pi/2]\), and \(\phi_1,\phi_2\in[0,2\pi)\). The phases of the two coupling pairs are \(\phi_A=\phi_1+\phi_2\) and \(\phi_B=\phi_1-\phi_2\)~\cite{Seiji2018}. Modulo \(2\pi\), the phase pairs \((\phi_1,\phi_2)\) and \((\phi_1+\pi,\phi_2+\pi)\) describe the same controls. For any fixed value of the dimensionless displacement \(\delta\), the energy gap remains constant along each phase sweep.

	We first consider a great circle on the centered sphere (\(\delta=0\)). For orthonormal vectors \(\mathbf a,\mathbf b\) spanning the sweep plane, let \(D_a=\sum_i a_i\Gamma_i\) and \(D_b=\sum_i b_i\Gamma_i\). For uniform rotation the Hamiltonian is
	\begin{equation}\label{eq:great_circle}
	 H(t)=-\frac{\hbar\omega_0}{2}
	 [D_a\cos(ut)+D_b\sin(ut)],
	\end{equation}
	where \(u\) is the signed angular velocity. We compare half-circle sweeps at \(u=\pm v\) with \(v>0\) and duration \(T=\pi/v\). Each starts in the ground doublet with projector \(P=(I_4+D_a)/2\). Parameter-space rotations in \(\mathrm{SO}(5)\) act by \(\mathrm{Spin}(5)\) unitaries, so all great circles of the same radius are equivalent.

	For the equal-phase sweep of Ref.~\cite{Seiji2018}, we set \(\theta_1=\pi/2\), \(\theta_2=\pi/4\), \(\phi_1=ut\), and \(\phi_2=0\) in Eq.~\eqref{eq:hyperspherical_map}. Then \(D_a=-(\Gamma_1+\Gamma_2)/\sqrt{2}\), \(D_b=-(\Gamma_3+\Gamma_5)/\sqrt{2}\), and
	\begin{equation}\label{eq:lab_path}
	 \mathbf q(t)=-\frac{\omega_0}{\sqrt{2}}
	 (\cos ut,\cos ut,\sin ut,0,\sin ut).
	\end{equation}
	The two states used in Ref.~\cite{Seiji2018} form an orthonormal basis of the initial ground doublet,
	\begin{align}
	 \ket{A}&=(\sqrt{2},-1,0,1)^{\mathsf T}/2,\nonumber\\
	 \ket{B}&=(0,-1,\sqrt{2},-1)^{\mathsf T}/2.
	 \label{eq:doublet_basis}
	\end{align}
	We write any pure initial state in the doublet as \(\ket{\psi_0}=\alpha\ket A+\beta\ket B\), with \(|\alpha|^2+|\beta|^2=1\).

	\subsection{Coherent evolution between the two doublets}

	The rotation \(U(t)=\exp(-iutG/2)\), with \(G=-iD_aD_b\), maps \(D_a\) to \(D_a\cos(ut)+D_b\sin(ut)\). Writing the rotating state as \(U^\dagger(t)\ket{\psi(t)}\) gives \(H_{\rm rot}=U^\dagger H U-i\hbar U^\dagger\dot U=-\hbar L/2\), with \(L=\omega_0D_a+uG\). Since \(D_a\) and \(G\) anticommute and both square to \(I_4\), \(L^2=\Omega^2 I_4\), where \(\Omega=\sqrt{\omega_0^2+u^2}\). The rotating-frame propagator is
	\begin{equation}\label{eq:G_solution}
	 W(t)=\exp(itL/2) = I_4\cos(\Omega t/2)+i(L/\Omega)\sin(\Omega t/2).
	\end{equation}

	The generators close under commutation, with \([D_a,D_b]=2iG\), \([D_b,G]=2iD_a\), and \([G,D_a]=2iD_b\). The laboratory-frame propagator is a Wei--Norman product of exponentials~\cite{WeiNorman1963,WeiNorman1964},
	\begin{equation}
	 U(t)W(t)=\exp(-iutG/2)\exp(itL/2).
	\end{equation}
	For uniform rotation both exponents are linear in time. Appendix~\ref{app:riccati} describes the corresponding Riccati equations for variable rates and more general paths.

	We introduce the time-dependent amplitudes
	\begin{align}
	 f(t)&=\cos(\Omega t/2)+i\frac{\omega_0}{\Omega}\sin(\Omega t/2),\\
	 g(t)&=i\frac{u}{\Omega}\sin(\Omega t/2).
	\end{align}
	Since \(D_a\ket{\psi_0}=\ket{\psi_0}\), the rotating state is \(W(t)\ket{\psi_0}=f\ket{\psi_0}+gG\ket{\psi_0}\). The generator \(G=-iD_aD_b\) acts on a bare column vector as \(G(x_1,x_2,x_3,x_4)^{\mathsf T}=(-x_1,-x_4,x_3,-x_2)^{\mathsf T}\). Multiplying the rotating state by \(U=cI_4-isG\), where \(c=\cos(ut/2)\) and \(s=\sin(ut/2)\), gives \(\ket{\psi(t)}=f_{\rm L}\ket{\psi_0}+g_{\rm L}G\ket{\psi_0}\), with
	\begin{equation}\label{eq:lab_amplitudes}
	 f_{\rm L}=c f-i s g,\qquad g_{\rm L}=c g-i s f .
	\end{equation}
	The \emph{exact} time-dependent wave function in the bare basis is
	\begin{equation}\label{eq:lab_spinor}
	 \ket{\psi(t)}=\frac12
	 \begin{pmatrix}
	  \sqrt{2}\,\alpha(f_{\rm L}-g_{\rm L})\\
	  -(\alpha+\beta)f_{\rm L}-(\alpha-\beta)g_{\rm L}\\
	  \sqrt{2}\,\beta(f_{\rm L}+g_{\rm L})\\
	  (\alpha-\beta)f_{\rm L}+(\alpha+\beta)g_{\rm L}
	 \end{pmatrix}.
	\end{equation}
	The state is normalized and reduces to \(\ket{\psi_0}\) at \(t=0\). At time \(t\), \(U(t)\ket{\psi_0}\) and \(U(t)G\ket{\psi_0}\) belong to the instantaneous ground and excited doublets, respectively. The excited-doublet occupation is
	\begin{equation}\label{eq:interdoublet_population}
	 p_{\rm e}(t)=|g(t)|^2
	 =\frac{u^2}{\Omega^2}\sin^2(\Omega t/2).
	\end{equation}
	The probability of leaving the ground doublet is independent of the initial superposition and even in \(u\). How, then, can the Hall response distinguish one state in the doublet from another? The answer lies in the interference of the two amplitudes.

	\subsection{Separation of precession and Berry curvature}

	Three transverse Clifford operators can be chosen as
	\begin{equation}\label{eq:transverse}
	 D_1=\frac{\Gamma_1-\Gamma_2}{\sqrt{2}},\quad
	 D_2=\frac{\Gamma_3-\Gamma_5}{\sqrt{2}},\quad
	 D_3=-\Gamma_4 .
	\end{equation}
	Each \(D_j\) anticommutes with \(D_a,D_b\) and thus commutes with \(G\). These relations give three conserved operators on the full four-level space,
	\begin{equation}
	 \Sigma_j=D_jG,\qquad [\Sigma_j,H(t)]=0 .
	 \label{eq:conserved_transverse}
	\end{equation}
	Indeed, both factors in \(\Sigma_j\) anticommute with each of the two generators in Eq.~\eqref{eq:great_circle}. Distinct \(\Sigma_j\) anticommute with one another.

	For an angular displacement \(\eta_j\) toward \(D_j\), the transverse force on the great circle is \(M_j=-\partial_{\eta_j}H/\hbar=\omega_0D_j/2\). The coordinate \(\eta_3\) measures displacement in \(\theta_1\) from the equator. At the starting point, \(\partial_{\eta_j}P=D_j/2\) and \(\partial_{\phi_1}P=D_b/2\). With the convention \(A_\mu^{mn}=i\langle m|\partial_\mu n\rangle\), the curvature \(F_{\mu\nu}=iP[\partial_\mu P,\partial_\nu P]P\) in the initial ground doublet is
	\begin{equation}\label{eq:F}
	 F_j\equiv F_{\eta_j\phi_1}
	 =\frac{i}{4}P[D_j,D_b]P
	 =\frac{1}{2}P\Sigma_j P.
	\end{equation}
	The last equality follows from \(D_aP=P\). Thus each conserved operator restricts to twice the corresponding curvature matrix. Moreover, \(PGP=0\), so \(U(t)\) parallel transports the initial basis along the great circle. In this basis the curvature matrices are constant along the sweep.

	Since \(D_j\) anticommutes with \(D_a\), its expectation vanishes separately in the two eigenspaces of \(D_a\). The rotation also leaves \(D_j\) invariant, \(U^\dagger D_j U=D_j\). The entire force comes from the interference term \(\omega_0\operatorname{Re}(f^*g)\langle\psi_0|\Sigma_j|\psi_0\rangle\). Substituting the amplitudes and extending by linearity to any initial density matrix \(\rho=P\rho P\) gives
	\begin{equation}\label{eq:slow_4lev}
	 \langle M_j(t;u)\rangle
	 =\frac{2\omega_0^2u}{\Omega^2}\sin^2(\Omega t/2)
	 \operatorname{tr}(\rho F_j).
	\end{equation}
	Equation~\eqref{eq:slow_4lev} holds at every time and to all orders in the sweep speed. Precession changes the magnitude of the response. Whenever the signals are nonzero, their ratios depend only on the initial curvature expectations, even when the excited-doublet occupation is appreciable.

	This result distinguishes the two protocols in Fig.~\ref{fig:protocol_schematic}. In the limit of a sufficiently slow turn-on, the state follows the ground doublet of \(H_{\rm rot}\), giving a steady force \((\omega_0/\Omega)v\langle F_j\rangle\) at speed \(v\)~\cite{Schroer2014,Roushan2014,Kolodrubetz2016}. An abrupt start at \(u=v\) populates both rotating-frame doublets coherently~\cite{Seiji2018}. The force oscillates about \((\omega_0^2/\Omega^2)v\langle F_j\rangle\). The two values agree to first order in \(v\). At finite speed both the mean and the phase at the end of the sweep matter.

	In the atomic experiment, the expectation value of \(\Gamma_4\) is the normalized population imbalance \(\langle\Gamma_4(t)\rangle\equiv\frac{n_1-n_2+n_3-n_4}{\sum_{\ell=1}^4 n_\ell}\), where \(n_\ell\) is the population of bare level \(\ell\). Substituting the amplitudes from Eq.~\eqref{eq:lab_spinor} into \(n_\ell/\sum_k n_k=|\langle\ell|\psi(t)\rangle|^2\) gives
	\begin{equation}\label{eq:gamma4_population}
	 \langle\Gamma_4(t)\rangle
	 =-\frac{2\omega_0u}{\Omega^2}\sin^2(\Omega t/2)
	 (|\alpha|^2-|\beta|^2).
	\end{equation}
	Thus the signals for \(\ket A\) and \(\ket B\) have opposite signs, and any equal-weight superposition gives zero in this channel. The other transverse forces involve \(\Gamma_1-\Gamma_2\) and \(\Gamma_3-\Gamma_5\). These components can be measured by rotating the basis before reading out the populations, as in the measurement of the Dirac-matrix expectations in Ref.~\cite{Seiji2018}.

	\section{Recovering non-Abelian curvature at finite speed}
	\label{sec:great_circle}

	\subsection{What survives the sweep average?}

	The force in Eq.~\eqref{eq:slow_4lev} starts at zero and periodically returns to zero. To extract the curvature, we compare the same initial state and acquisition time \(T\) for the two sweep directions. Let \(\overline M_j^{\pm}=T^{-1}\int_0^T\langle M_j(t;\pm v)\rangle\,dt\). The Hall signal changes sign with \(u\), so taking the difference cancels any common background. Integrating the oscillation gives
	\begin{align}
	 \widehat F_j
	 &\equiv\frac{\overline M_j^+-\overline M_j^-}{2v}
	   =K(v,T)\operatorname{tr}(\rho F_j),\label{eq:equivalence}\\
	 K(v,T)&=\frac{\omega_0^2}{\omega_0^2+v^2}
	 \left[1-\frac{\sin(\Omega T)}{\Omega T}\right].\label{eq:rate_factor}
	\end{align}
	The prefactor in Eq.~\eqref{eq:rate_factor} gives the response averaged over a precession period. The bracket accounts for any incomplete period. For a half-circle, \(T=\pi/v\), both factors approach unity as \(v/\omega_0\to0\), recovering the linear response in Eq.~\eqref{Mmu}.

	A complete precession period can still leave a bias. At \(v/\omega_0=1/\sqrt{3}\), a half-circle spans exactly one period, \(\Omega T=2\pi\). The excited-doublet population reaches \(1/4\) and returns to zero [Eq.~\eqref{eq:interdoublet_population}], yet \(K=3/4\).

	Since \(\sin(\Omega T)<\Omega T\) for \(T>0\), division by \(K\) recovers the curvature expectation at any finite speed in this coherent protocol. At high speeds, small \(K\) amplifies measurement errors.

	\subsection{Three noncommuting matrices from one trajectory}

	Since \([\Sigma_j,P]=0\), the projections \(S_j=P\Sigma_j P=2F_j\) inherit the Clifford algebra of the conserved operators,
	\begin{equation}\label{eq:curvature_algebra}
	 \{S_j,S_k\}=2\delta_{jk}P.
	\end{equation}
	In the basis of Eq.~\eqref{eq:doublet_basis}, we find
	\begin{equation}\label{eq:curvature_basis}
	 (F_1,F_2,F_3)=\tfrac12(-\tau_x,-\tau_y,\tau_z).
	\end{equation}
	Here \(\tau_{x,y,z}\) are the Pauli matrices. Thus \([F_1,F_2]=iF_3\) and likewise for cyclic permutations.

	\begin{figure}[!b]
	 \centering
	 \includegraphics[width=\columnwidth]{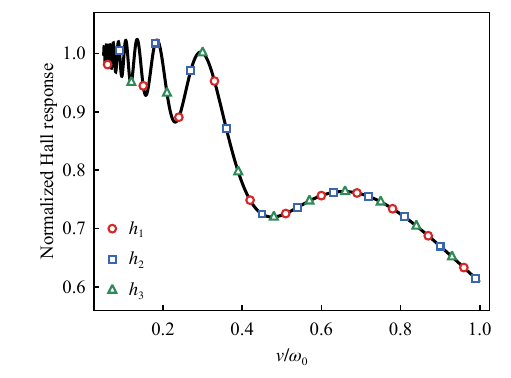}
	 \caption{Normalized Hall signals \(h_1=-2\widehat F_1^{(C)}\), \(h_2=-2\widehat F_2^{(D)}\), and \(h_3=2\widehat F_3^{(A)}\). The solid line gives \(K(v,\pi/v)\) [Eq.~\eqref{eq:rate_factor}]. Symbols show laboratory-frame simulations at staggered speeds.}
	 \label{fig:three_channel}
	\end{figure}

	For the four initial states, we choose \(\ket A\), \(\ket B\), and their superpositions~\cite{Kolodrubetz2016,Seiji2018}
	\begin{equation}\label{eq:tomography_states}
	 \ket C=\frac{\ket A+\ket B}{\sqrt{2}},\qquad
	 \ket D=\frac{\ket A+i\ket B}{\sqrt{2}}.
	\end{equation}
	The states \(\ket A\), \(\ket C\), and \(\ket D\) are the \(+1\) eigenstates of \(\tau_z\), \(\tau_x\), and \(\tau_y\), respectively. For the Hall estimates \(\widehat F_j^{(X)}\) with initial state \(\ket X\), Eqs.~\eqref{eq:equivalence} and~\eqref{eq:curvature_basis} predict
	\begin{equation}\label{eq:channel_signals}
	 \widehat F_3^{(A)}=-\widehat F_1^{(C)}
	 =-\widehat F_2^{(D)}=\frac{K(v,T)}{2}.
	\end{equation}
	For half-circle sweeps, the three normalized signals thus coincide with \(K(v,\pi/v)\) [Fig.~\ref{fig:three_channel}].

	\begin{figure*}[!t]
	 \centering
	 \includegraphics[width=\textwidth]{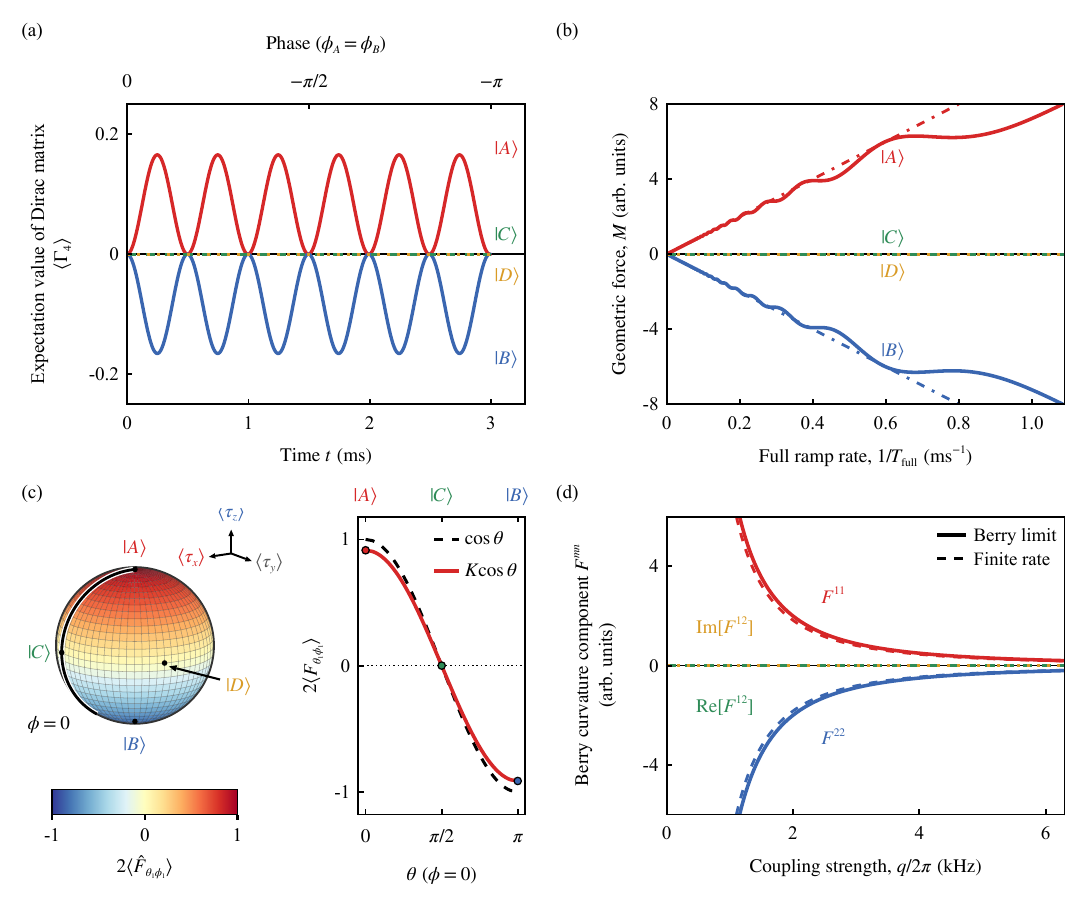}
	 \caption{Analytic Hall response on a zero-detuning great circle for the observables in Fig.~5B--E of Ref.~\cite{Seiji2018}. (a) Population imbalance \(\langle\Gamma_4(t)\rangle\) for four initial states during an equal-phase half-circle with \(u<0\) and \(T_{\rm full}=6\,{\rm ms}\). In (a)--(c), \(\omega_0/(2\pi)=2\,{\rm kHz}\). (b) Scaled average force \(M=40\overline M_{\theta_1}/\omega_0\) versus inverse period. The dash-dotted lines give the linear response. (c) Curvature estimate \(K\cos\theta\) on the initial-state Bloch sphere and along the \(\phi=0\) meridian (red solid), compared with the geometric value \(\cos\theta\) (black dashed). (d) Cartesian curvature for the opposite-phase sweep, scaled as \(F^{mn}=16\,{\rm kHz}^2(2\pi)^2\mathcal F_{\phi_2\theta_2}^{mn}\). Solid and dashed lines give the geometric and finite-rate results, respectively. In (c) and (d) we illustrate half-circle sweeps at \(v/\omega_0=0.25\).}
	 \label{fig:sugawa_curvature}
	\end{figure*}

	We use all four preparations to reconstruct each matrix. For a fixed channel \(j\), let \(m_X=\widehat F_j^{(X)}/K\) and \(\overline m=(m_A+m_B)/2\). Equation~\eqref{eq:equivalence} gives \(m_X=\langle X|F_j|X\rangle\), so
	\begin{align}
	 (F_j)_{AA}&=m_A,\qquad (F_j)_{BB}=m_B,\nonumber\\
	 (F_j)_{AB}&=m_C-\overline m+i(\overline m-m_D).
	 \label{eq:curvature_tomography}
	\end{align}
	Hermiticity fixes the remaining entry. Because \(K\) is independent of both the preparation and the readout, the same calibration recovers all three matrices in a common basis.

	\subsection{Connection to the atomic measurements}
	\label{sec:atomic_readout}

	The population measurement in Fig.~5B of Ref.~\cite{Seiji2018} selects the third of these channels. For the equal-phase sweep, \(\ket A\) and \(\ket B\) give opposite deflections and both equal-weight superpositions give zero [Fig.~\ref{fig:sugawa_curvature}(a)]. With the experimental convention \(T_{\rm full}=2\pi/v=2T\) and \(\overline M_{\theta_1}^{(X)}=(\overline M_3^{+(X)}-\overline M_3^{-(X)})/2\), the averaged forces are
	\begin{align}
	 \overline M_{\theta_1}^{(A)} &=-\overline M_{\theta_1}^{(B)}
	   =\frac{v}{2}K(v,T_{\rm full}/2), \nonumber\\
	 \overline M_{\theta_1}^{(C)} &=\overline M_{\theta_1}^{(D)}=0.
	 \label{eq:avg_force_ABCD}
	\end{align}
	At low speed the two nonzero forces approach the linear responses \(\pm v/2\). As the speed increases, a reduction in the mean amplitude competes with oscillations set by the sweep duration [Fig.~\ref{fig:sugawa_curvature}(b)].

	For an initial state \(\cos(\theta/2)\ket A+e^{i\phi}\sin(\theta/2)\ket B\), the geometric signal is \(2\langle F_{\theta_1\phi_1}\rangle=\cos\theta\) because \(F_{\theta_1\phi_1}=\tau_z/2\). The finite-rate estimate retains this angular dependence across the entire Bloch sphere [Fig.~\ref{fig:sugawa_curvature}(c)]. Only its amplitude changes, by the factor \(K\).

	The three curvature components in Eq.~\eqref{eq:curvature_basis} share the sweep direction \(\phi_1\). To evaluate the second Chern form we also need the curvature in a complementary plane. The opposite-phase sweep of Fig.~5E of Ref.~\cite{Seiji2018} starts at the same point and varies \(\phi_2\) along \(D_b'=(-\Gamma_3+\Gamma_5)/\sqrt{2}\). Since \(D_b'\) anticommutes with \(D_a\), the same calibration applies. The tangent for increasing \(\theta_2\) is \(-D_1\) at the starting point. The projector formula then gives \(F_{\phi_2\theta_2}=\tau_z/2\). Each derivative in the orthonormal Cartesian frame contributes a factor \(1/\omega_0\) (Appendix~\ref{app:coordinates}), giving
	\begin{equation}\label{eq:cartesian_scaling}
	 \mathcal F_{\phi_2\theta_2}
	   =\frac{\tau_z}{2\omega_0^2}.
	\end{equation}
	At fixed \(v/\omega_0\) the factor \(K\) for a half-circle is independent of the radius \(q=\omega_0\). The measured response therefore retains the \(1/q^2\) dependence of the geometric curvature [Fig.~\ref{fig:sugawa_curvature}(d)].

	We orient the four-sphere by the coordinate order \((\theta_1,\theta_2,\phi_1,\phi_2)\), counting each pair of physical phases only once. Rotational symmetry on the centered sphere then gives \(C_2=2\operatorname{tr}(F_{\theta_1\phi_1}F_{\phi_2\theta_2})=1\) for the ground doublet~\cite{Kolodrubetz2016,Seiji2018}, in agreement with the measured \(0.97(6)\)~\cite{Seiji2018}. These two complementary matrices are both proportional to \(\tau_z\) at the starting point. The charge measurement thus exploits symmetry to infer a global invariant from two commuting components. The tomography in Eq.~\eqref{eq:curvature_tomography} resolves the noncommuting components of the local curvature.

	\section{Probing the topological transition via the second Chern number}
	\label{sec:displaced}

	The topological transition occurs at \(\delta=1\), when the south pole of the displaced four-sphere meets the Yang monopole and the energy gap closes. As the sphere ceases to enclose the monopole, the second Chern number \(C_2\) of the ground doublet jumps from \(+1\) to \(0\)~\cite{Kolodrubetz2016,Seiji2018}. Why does the estimate \(\widehat C_2\) obtained from the Hall response at finite speed vary smoothly across this transition? To trace this rounding to its local origin, we solve the dynamics along circles of latitude, whose planes generally miss the monopole.

	\subsection{How a perpendicular offset splits the precession}
	\label{sec:offset_circle}

	We first consider an offset perpendicular to the sweep plane. This includes latitude sweeps, detuned equatorial sweeps, and the path in Fig.~3C of Ref.~\cite{Seiji2018}. Let \(r>0\) be the radius and \(m\) the signed offset, both in angular-frequency units. With \(D_c\) a third Clifford operator that anticommutes with \(D_a,D_b\) and satisfies \(D_c^2=I_4\), the Hamiltonian becomes
	\begin{equation}\label{eq:offset_hamiltonian}
	 H(t)=-\frac{\hbar}{2}\bigl[r\bigl(D_a\cos(ut)+D_b\sin(ut)\bigr)+mD_c\bigr].
	\end{equation}
	Of the three transverse operators, the combination \(D_cG\) along the offset remains conserved. The two orthogonal combinations anticommute with \(D_cG\) and couple its two sectors. The rotation \(U(t)=\exp(-iutG/2)\) leaves \(D_c\) fixed, so \(H_{\rm rot}=-\hbar L_m/2\) with \(L_m=rD_a+mD_c+uG\).

	The projectors \(\mathcal P_s=(I_4+sD_cG)/2\), \(s=\pm1\), commute with both \(U(t)\) and \(L_m\). Since \(G\mathcal P_s=sD_c\mathcal P_s\), the sector generator \(L_s=rD_a+(m+s u)D_c\) squares to \(\Omega_s^2 I_4\), with \(\Omega_s=\sqrt{r^2+(m+s u)^2}\). For an arbitrary initial state, write \(\ket{\psi_s}=\mathcal P_s\ket{\psi_0}\). The laboratory-frame wave function is
	\begin{equation}\label{eq:offset_propagator}
	 \ket{\psi(t)}=U(t)\sum_{s=\pm1}
	 \left[I_4\cos\frac{\Omega_s t}{2}
	      +\frac{iL_s}{\Omega_s}\sin\frac{\Omega_s t}{2}\right]\ket{\psi_s}.
	\end{equation}

	For preparation in the ground doublet, let \(q=|\mathbf q|=\sqrt{r^2+m^2}\). Then \((rD_a+mD_c)\ket{\psi_s}=q\ket{\psi_s}\). The partner state \(\ket{\chi_s}=(rD_c-mD_a)\ket{\psi_s}/q\) lies in the excited doublet in the same sector, since \(rD_c-mD_a\) anticommutes with \(rD_a+mD_c\) and commutes with \(D_cG\). The wave function becomes
	\begin{align}
	 \ket{\psi(t)}&=U(t)\sum_{s=\pm1}
	    \big[f_s(t)\ket{\psi_s}+g_s(t)\ket{\chi_s}\big],
	    \label{eq:offset_wave_function}\\
	 f_s(t)&=\cos\frac{\Omega_s t}{2}
	    +i\frac{q+s u m/q}{\Omega_s}\sin\frac{\Omega_s t}{2},\\
	 g_s(t)&=i\frac{s u r}{q\Omega_s}\sin\frac{\Omega_s t}{2}.
	\end{align}
	The states \(U(t)\ket{\psi_s}\) and \(U(t)\ket{\chi_s}\) lie in the instantaneous ground and excited doublets, respectively. For \(m=0\) both sectors precess at the same frequency and Eq.~\eqref{eq:offset_propagator} reduces to \(U(t)W(t)\ket{\psi_0}\) with \(\omega_0=r\). At nonzero \(m\) and \(u\), the two frequencies differ. The force along the offset samples the two sectors separately, whereas a transverse force connecting them also depends on their relative phase. A single great-circle correction can therefore no longer be assumed.

	\begin{figure*}[!t]
	 \centering
	 \includegraphics[width=\textwidth]{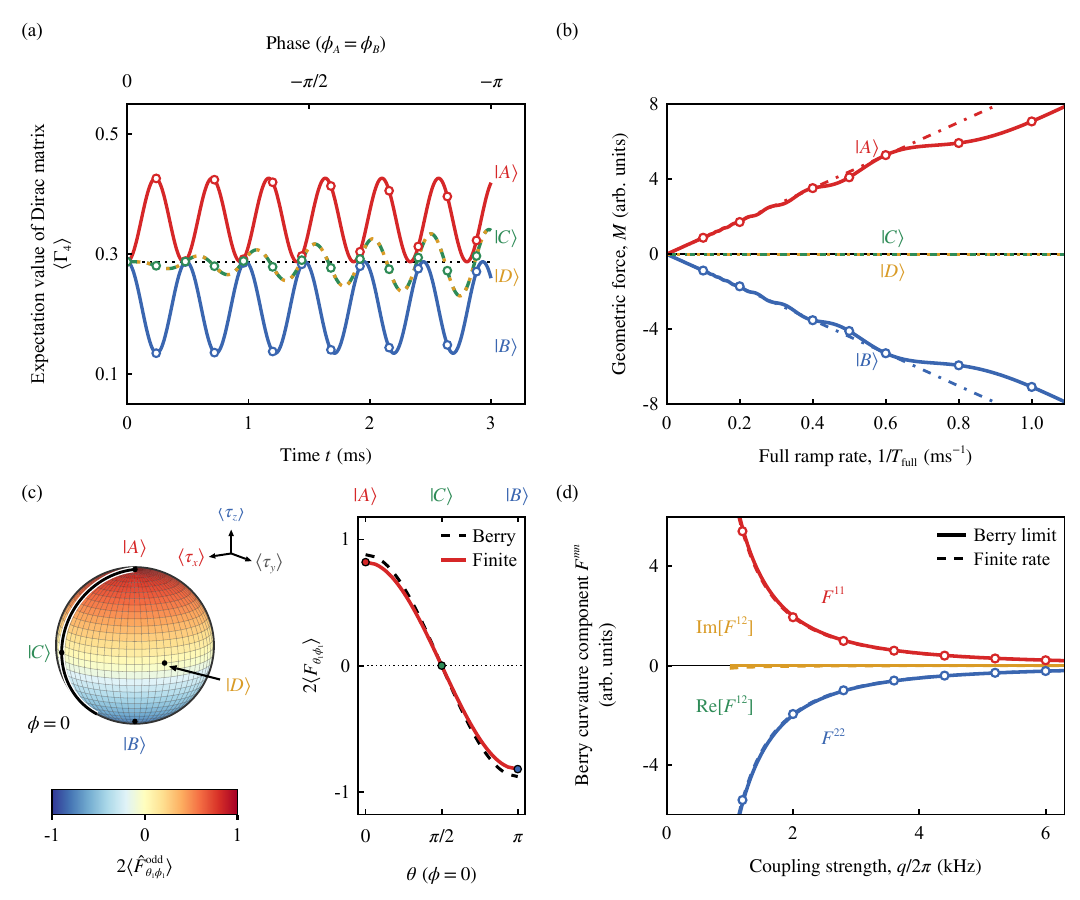}
	 \caption{Equatorial Hall response on the displaced sphere (\(\delta=0.3\)) for the parameters and normalizations of Fig.~\ref{fig:sugawa_curvature}. (a) Population imbalance during the half-circle sweep. The dotted line marks the adiabatic background. (b) The part of the average force odd under sweep reversal, compared with linear response (dash-dotted). (c) Curvature estimate on the Bloch sphere of the detuned ground doublet. The meridian cut compares the finite-rate estimate (red solid) with the geometric value (black dashed). (d) Cartesian curvature for the opposite-phase sweep. Dashed lines give the estimates after a full circle with adiabatic transport undone, and solid lines give the geometric values. Open circles in (a), (b), and (d) show numerical results in the laboratory frame.}
	 \label{fig:sugawa_detuning}
	\end{figure*}

	\subsection{Local Hall measurements on a displaced four-sphere}
	\label{sec:detuned_response}

	We choose the displacement along \(q_4\) in Eq.~\eqref{eq:hyperspherical_map} so that each sweep has a fixed gap. This choice gives an exact response at every latitude and lets us identify the regions responsible for the bias in the measured charge. For both phase scans at \(\theta_2=\pi/4\), Eq.~\eqref{eq:offset_propagator} applies with
	\begin{equation}
	 r=\omega_0\sin\theta_1,\qquad
	 m=\omega_0(\cos\theta_1+\delta),\qquad D_c=\Gamma_4.
	\end{equation}
	The circle is centered on the monopole (\(m=0\)) when \(\cos\theta_1=-\delta\) and \(|\delta|<1\). On the centered sphere, only the equator meets this condition. The gap \(\hbar\omega_0 R\), with \(R=\sqrt{1+2\delta\cos\theta_1+\delta^2}\), is constant along each latitude but varies between latitudes for \(\delta\ne0\).

	In the transition measurement of Sugawa \textit{et al.}~\cite{Seiji2018}, the displacement lies along the initial coupling direction \(D_a\), within the sweep plane. The drive follows a meridian and the gap changes during the sweep. A rotation of the entire setup preserves the angle between the offset and the sweep plane, so these protocols remain distinct. We return to the meridian measurement after analyzing the latitudes.

	At each latitude, rotate the starting basis in Eq.~\eqref{eq:doublet_basis} by \(\exp(\gamma\Gamma_4D_a/2)\), where \(\cos\gamma=r/q\) and \(\sin\gamma=m/q\). For the equal-phase sweep, \(\Gamma_4G=-\Sigma_3\) commutes with this rotation. Thus the rotated \(\ket A\) and \(\ket B\) belong to sectors \(s=-1\) and \(+1\), respectively. At the equator, \(r=\omega_0\) and \(m=\delta\omega_0\), so Eq.~\eqref{eq:offset_wave_function} gives
	\begin{align}
	 \langle\Gamma_4(t;u)\rangle_{A,B}
	 &= \frac{\delta}{\sqrt{1+\delta^2}}
	    \mp \frac{2\omega_0 u}{\sqrt{1+\delta^2}\,\Omega_\mp^2}
	    \sin^2\!\left(\frac{\Omega_\mp t}{2}\right), \nonumber\\
	 \langle\Gamma_4(t;u)\rangle_{C,D}
	 &= \frac{1}{2}\bigl[\langle\Gamma_4(t;u)\rangle_A+\langle\Gamma_4(t;u)\rangle_B\bigr],
	 \label{eq:detuned_gamma4_trace}
	\end{align}
	where \(\Omega_\pm=\sqrt{\omega_0^2+(\delta\omega_0\pm u)^2}\). Here \(q=\omega_0\sqrt{1+\delta^2}\). The signals for \(\ket A\) and \(\ket B\) start from the same adiabatic background and oscillate at different frequencies [Fig.~\ref{fig:sugawa_detuning}(a)]. Taking the part odd in \(u\) removes the background and gives opposite Hall signals for the two states [Fig.~\ref{fig:sugawa_detuning}(b)].

	The equatorial ground-state projector gives the geometric curvatures
	\begin{align}
	 F_{\theta_1\phi_1} &= \frac{\tau_z}{2(1+\delta^2)^{3/2}}, \nonumber\\
	 F_{\phi_2\theta_2} &= \frac{\tau_z}{2(1+\delta^2)}, \qquad
	 F_{\eta_1\phi_1} = -\frac{\tau_x}{2(1+\delta^2)} ,
	 \label{eq:detuned_curvatures}
	\end{align}
	where \(\eta_1\) is the displacement toward \(D_1\) in Eq.~\eqref{eq:transverse}. The two components \(F_{\theta_1\phi_1}\) and \(F_{\eta_1\phi_1}\) still fail to commute. Their magnitudes, however, now depend differently on the displacement.

\begin{figure}[!tb]
	 \centering
	 \includegraphics[width=\columnwidth]{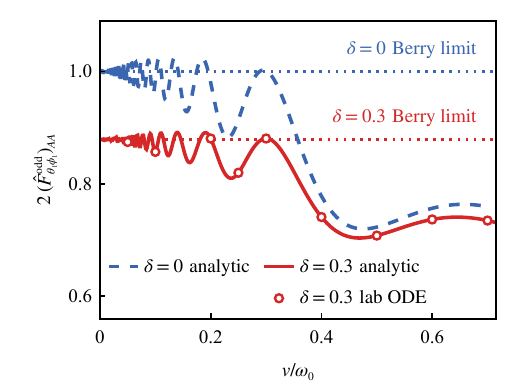}
	 \caption{Equatorial curvature estimate \(2(\widehat F_{\theta_1\phi_1}^{\rm odd})_{AA}\) from Eq.~\eqref{eq:detuned_F1_equator_odd} for \(\delta=0\) (blue dashed) and \(\delta=0.3\) (red solid). Dotted lines mark the respective geometric limits \((1+\delta^2)^{-3/2}\). Open circles show laboratory-frame simulations for \(\delta=0.3\).}
	 \label{fig:dynamic_curvature}
	\end{figure}

	At a general latitude, we sweep \(\phi_1\) at \(u=-v\) for \(T=\pi/v\). Subtracting the adiabatic force \(-\omega_0\delta\sin\theta_1/(2R)\) from the average and dividing by \(-v\) gives a diagonal curvature estimate. Its entry in sector \(s\) is
	\begin{align}
	 \widehat F_{\theta_1\phi_1}^{(s)}(\theta_1,\delta;v)
	 &=\frac{\omega_0^2\sin\theta_1}{2R\,\Omega_s^2}
	   \left[-s(1+\delta\cos\theta_1)+\frac{v}{\omega_0}\cos\theta_1\right] \nonumber\\
	 &\quad\times\left[1-\frac{\sin(\Omega_s T)}{\Omega_s T}\right],
	 \label{eq:detuned_F1_closed}
	\end{align}
	where \(\Omega_s=\sqrt{r^2+(m-s v)^2}\) for \(s=\pm 1\). Antisymmetrizing over opposite sweep directions at the equator (\(\theta_1=\pi/2\)) gives
	\begin{equation}\label{eq:detuned_F1_equator_odd}
	 \widehat F_{\theta_1\phi_1}^{\rm odd}\Big|_{\theta_1=\pi/2}
	 =\frac{\tau_z}{4\sqrt{1+\delta^2}}\sum_{s=\pm 1}
	  \frac{\omega_0^2}{\Omega_s^2}\left[1-\frac{\sin(\Omega_s T)}{\Omega_s T}\right],
	\end{equation}
	which reduces to \(K(v,T)F_{\theta_1\phi_1}\) at \(\delta=0\). For \(\delta\ne0\), both precession frequencies enter the average, changing the oscillations with sweep speed [Fig.~\ref{fig:dynamic_curvature}]. The slow-sweep limit recovers Eq.~\eqref{eq:detuned_curvatures}.

	The complementary measurement sweeps \(\phi_2=vt\) over a full period \(T_{\rm full}=2\pi/v\). Its force \(M_{\theta_2}=-\partial_{\theta_2}H/\hbar\) couples the two sectors of this sweep. To compare successive readouts we undo the adiabatic rotation within the doublet. Let \(V_0\) contain the two rotated starting states. Along this path an instantaneous frame is \(V(\phi_2)=e^{-i\phi_2 J}V_0\), where \(J=\operatorname{diag}(0,1,0,-1)\). The connection \(V_0^\dagger J V_0=(1-m/q)\tau_x/2\) gives the transport matrix \(B(t)=\exp[ivt(1-m/q)\tau_x/2]\).

	Let \(\Psi(t)\) be the two columns obtained by evolving \(V_0\) with Eq.~\eqref{eq:offset_propagator} using \(D_b'\) in place of \(D_b\). The adiabatic background vanishes in this channel. Reversing the index order of the measured response gives
	\begin{equation}\label{eq:complementary}
	 \widehat F_{\phi_2\theta_2}=-\frac{1}{v T_{\rm full}}
	 \int_0^{T_{\rm full}}\!\! B\Psi^\dagger M_{\theta_2}(\phi_2(t))\Psi B^\dagger\,dt .
	\end{equation}
	The integrand contains only products of sines and cosines. At finite speed the relative phase between sectors can generate a \(\tau_y\) component in addition to the geometric \(\tau_z\) component. The \(\tau_y\) contribution appears in the imaginary off-diagonal signal in Fig.~\ref{fig:sugawa_detuning}(d).

	Comparing Figs.~\ref{fig:sugawa_curvature} and~\ref{fig:sugawa_detuning}, we see the effect of detuning most clearly in the traces for \(\ket C\) and \(\ket D\) in panels (a). At \(\delta=0\), the two sectors of the rotating-frame wave function precess at a common frequency \(\Omega\). Their contributions to the population imbalance cancel at every instant. At \(\delta=0.3\), each equal-weight superposition evolves at two frequencies, \(\Omega_+\) and \(\Omega_-\), and the imbalance oscillates even after subtraction of the adiabatic background. Sweep reversal interchanges the frequencies, leaving this oscillation unchanged. Both states thus give zero Hall signal in panels (b). In both figures the curvature readout retains its \(\cos\theta\) dependence in (c) and its \(1/q^2\) scaling at fixed \(v/\omega_0\) in (d).

	\subsection{Finite-rate rounding of the topological transition}

	Rotational symmetry about \(q_4\) determines the geometric charge from one pair of complementary curvatures per latitude (Appendix~\ref{app:critical}). We use this pair to define the finite-speed estimate. Combining the half-circle and full-circle responses in Eqs.~\eqref{eq:detuned_F1_closed} and~\eqref{eq:complementary} in the same initial basis at \(\theta_2=\pi/4\) gives
	\begin{equation}
	 \widehat C_2(\delta,v)=\frac32\int_0^\pi
	 \operatorname{tr}\!\left[
	 \widehat F_{\theta_1\phi_1}\widehat F_{\phi_2\theta_2}\right]d\theta_1 .
	 \label{eq:detuned_chern_readout}
	\end{equation}

\begin{figure*}[!t]
	 \centering
	 \includegraphics[width=\textwidth]{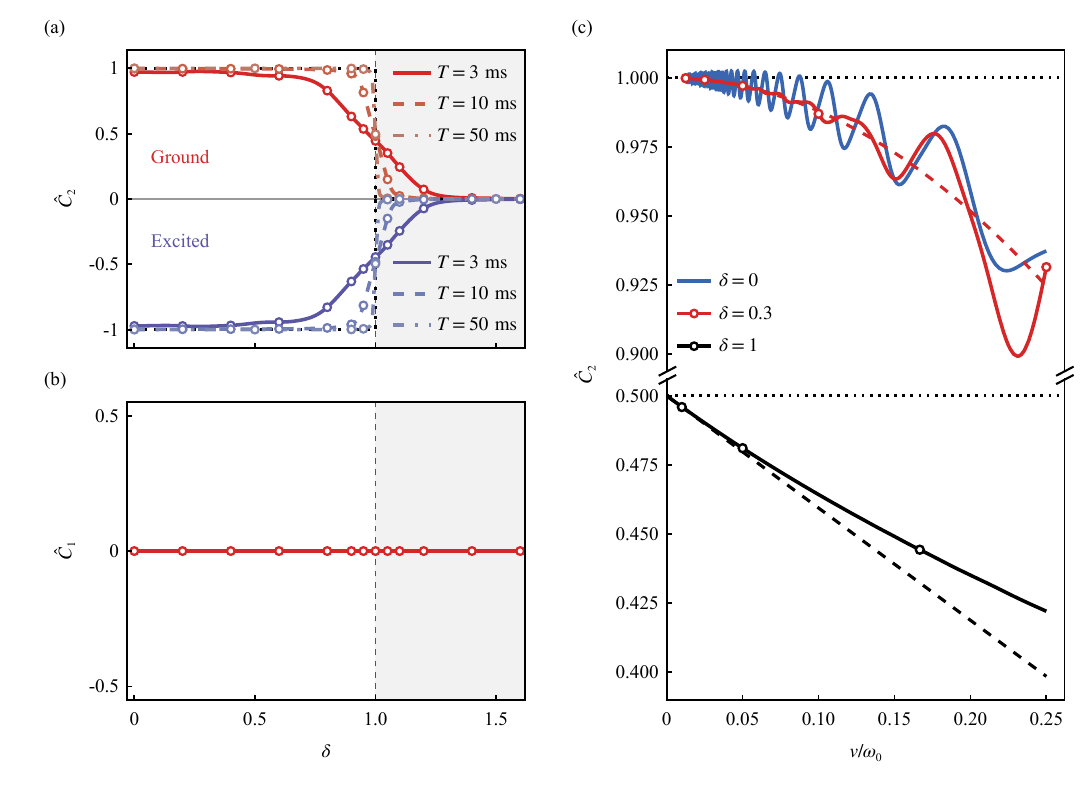}
	 \caption{Topological transition probed by latitude sweeps at \(\omega_0/(2\pi)=2\,{\rm kHz}\). (a) Ground (red) and excited (blue-violet) doublets at full periods \(T=T_{\rm full}=2\pi/v\) of \(3\) (solid), \(10\) (dashed), and \(50\,{\rm ms}\) (dash-dotted). Dotted lines mark the geometric step. Shading indicates \(\delta>1\). (b) Opposite sweeps give \(\widehat C_1=0\) for both doublets. (c) Solid curves show the ground-doublet estimate \(\widehat C_2\) versus sweep speed for \(\delta=0\) (blue), \(0.3\) (red), and \(1\) (black). The red and black dashed curves give the quadratic and linear approximations in Eq.~\eqref{eq:critical_scaling}, respectively. Dotted lines mark the slow-sweep limits \(1\) and \(1/2\). Open circles show ground-doublet simulations in the laboratory frame for all three periods in (a), \(T=3\,{\rm ms}\) in (b), and \(\delta=0.3\) and \(1\) in (c). Excited-doublet circles in (a) follow by sign reversal.}
	 \label{fig:sugawa_transition}
	\end{figure*}

	Figure~\ref{fig:sugawa_transition}(a) shows how the jump in \(C_2\) emerges as the sweep slows. For the ground doublet, \(\widehat C_2\) approaches \(+1\) for \(|\delta|<1\) and zero for \(|\delta|>1\). Near \(\delta=1\), the small gap at the south pole makes the polar response particularly sensitive to the sweep speed. As the monopole leaves the sphere, the contribution from the polar region changes sign [Eq.~\eqref{eq:detuned_chern_density}]. Its suppression lowers \(\widehat C_2\) just below \(\delta=1\) and raises it just above, rounding the step. Such rounding was found numerically in the spin-\(3/2\) quadrupole model~\cite{Kolodrubetz2016} and observed in the atomic experiment~\cite{Seiji2018}. A similar rounding occurs in measurements of the first Chern number in qubits and NV centers~\cite{Schroer2014,Roushan2014,Lee2023}.

	Only the \(\tau_z\) components contribute to the trace in Eq.~\eqref{eq:detuned_chern_readout}. With the same sector ordering in both doublets, switching doublets reverses this component of \(\widehat F_{\theta_1\phi_1}\) and preserves that of \(\widehat F_{\phi_2\theta_2}\). The two charge estimates are therefore equal and opposite. Reversing a sweep preserves these components after division by the signed speed, so antisymmetrizing the forces leaves \(\widehat C_2\) unchanged.

	The first Chern number instead depends on the trace of a single curvature matrix. Reversing the sweep exchanges the two frequencies in Eq.~\eqref{eq:detuned_F1_closed}. The identity terms in the two signed estimates then cancel. On the two-sphere at fixed \(\theta_2=\pi/4\) and \(\phi_2=0\), the azimuthal integral cancels the normalization \(1/(2\pi)\), giving
	\begin{equation}
	 \widehat C_1=\int_0^\pi\operatorname{tr}
	 \bigl(\widehat F_{\theta_1\phi_1}^{\rm odd}\bigr)\,d\theta_1=0 .
	\end{equation}
	This cancellation holds at every latitude for either doublet [Fig.~\ref{fig:sugawa_transition}(b)].

	The minimum gap alone does not determine the transition width. At the speeds shown, the experimental meridian sweeps give a broader transition than latitude sweeps at the same minimum gap [Appendix~\ref{app:sugawa_fig6b}, Fig.~\ref{fig:sugawa_fig6b_reproduction}]. Along a meridian the force depends on the preceding evolution through a varying gap, and the two protocols weight the measured curvatures differently.

	\subsection{Slow sweeps at fixed displacement}

	Figure~\ref{fig:sugawa_transition}(c) compares \(\widehat C_2\) for the ground doublet at three displacements. The spheres at \(\delta=0\) and \(0.3\) both enclose the monopole. Despite their different equatorial curvatures (Fig.~\ref{fig:dynamic_curvature}), their integrated responses approach unity. For \(\varepsilon=v/\omega_0\to0^+\) and \(\Phi=\pi/\varepsilon\), we find
	\begin{align}
	 \widehat C_2(0,v)&=1-\frac{3\varepsilon}{\pi^3}
	 \big[\sin\Phi-\tfrac18\sin(2\Phi)\big]+O(\varepsilon^2),\nonumber\\
	 \widehat C_2(0.3,v)&=1-\kappa\varepsilon^2+o(\varepsilon^2),\nonumber\\
	 \widehat C_2(1,v)&=\tfrac12-A\varepsilon+O(\varepsilon^2),
	 \label{eq:critical_scaling}
	\end{align}
	where \(\kappa\simeq1.20646\) and \(A\simeq0.405833\) (Appendix~\ref{app:critical}).

	On the centered sphere the gap is independent of latitude. The rapid phases \(\Phi\) and \(2\Phi\) of the half-circle and full-circle sweeps survive integration, giving oscillations of order \(\varepsilon\). The leading oscillation is periodic in \(1/v\), so successive peaks crowd together as \(v\) decreases. At \(\delta=0.3\), the local forces still oscillate, but the leading oscillations cancel in the integral. For any fixed \(0<\delta<1\), the deviation of \(\widehat C_2(\delta,v)\) from unity is then \(O(\varepsilon^2)\).

	At \(\delta=1\) the gap closes at the south pole, so the geometric \(C_2\) is undefined. The punctured sphere projects onto a hemisphere, giving the dynamical limit \(1/2\). Since the gap near the pole is \(\hbar\omega_0(\pi-\theta_1)\) to leading order, the drive suppresses the response over an angular interval of width \(O(\varepsilon)\). The geometric weight per unit angle remains nonzero there, giving a linear correction.

	\FloatBarrier

	\section{Conclusion and Outlook}
	\label{sec:conclusion}

	We have obtained the exact dynamical Hall response of a quantum-simulated Yang monopole for uniform circular sweeps with a constant energy gap. On a great circle, the excitation probability is independent of the initial state within the ground doublet. Interference between the doublets makes each transverse force proportional to the initial expectation value of the corresponding curvature matrix. After an abrupt start, the half-circle average of each force agrees to first order in the sweep speed with the local force for a smooth ramp. Beyond linear response, three conserved operators allow us to recover three noncommuting Berry curvature matrices with a single calibration.

	The atomic system of Sugawa \textit{et al.}~\cite{Seiji2018} offers a direct test of this common calibration. Repeating the same sweep with different initial states and readout bases should yield three normalized Hall signals that fall on a single curve when plotted against sweep speed [Fig.~\ref{fig:three_channel}]. For a half-circle sweep lasting one precession period, we predict that the excited doublet is empty at the end of the sweep, yet all three signals are only three quarters of their linear-response values.

	Near the topological transition, the small gap at the south pole suppresses the Hall response and rounds the measured jump in the second Chern number. Our calculations suggest that the transition could be resolved more sharply by replacing the experimental meridian sweeps with latitude sweeps at the same speed and minimum gap. At the gap closing, the geometric invariant is undefined, while the ground-doublet estimate from latitude sweeps approaches one half linearly as the sweep slows.

	The Yang monopole provides the gauge field in Zhang and Hu's theory of the four-dimensional quantum Hall effect~\cite{ZhangHu2001}. In lower-dimensional lattices, tunable phases can supply the missing momentum coordinates~\cite{Kraus2013}, as demonstrated in optical superlattices~\cite{Lohse2018} and photonic waveguide arrays~\cite{Zilberberg2018}. In simulations of four-dimensional lattice Dirac models~\cite{Qi2008}, our solution could guide measurements of non-Abelian Berry curvature at finite sweep speeds.

	\begin{acknowledgments}
	On August 19, 2016, prior to the publication of the paper by Sugawa \textit{et al.} in \textit{Science}~\cite{Seiji2018}, Professor I. Spielman delivered a seminar at the Institute for Advanced Study, Tsinghua University, titled ``Topological transition from a non-Abelian Yang-Mills monopole.'' Professor C.~N. Yang attended the talk and engaged in an in-depth discussion with Professor I. Spielman. J.Y. also attended the seminar but remained puzzled as to how the experimental \emph{time-evolved-state protocol} could effectively probe the non-Abelian Berry curvature and the Yang monopole, given that the dynamical Hall response theory was formulated for an \emph{instantaneous-eigenstate protocol}. Professor Yang passed away on October 18, 2025, more than a year ago. We revisited this old problem and found the exact solution presented here. Had he been able to read the solution, perhaps he would have appreciated it. This paper is dedicated to the memory of Professor C.~N. Yang.

We thank Professor Chang-Pu Sun for indicating the potential application of the Wei--Norman theorem to solve this problem. This work is supported by the National Key R\&D Program of China (Grant No.~2025YFA1411601), the National Natural Science Foundation of China (Grant No.~12374478), and the Innovational Fund for Scientific and Technological Personnel of Hainan Province (Grant No.~KJRC2023B11).
	\end{acknowledgments}

	\appendix

	\section{Wei--Norman representation and Riccati equations for four-level dynamics}
	\label{app:riccati}

	The separation in Eq.~\eqref{eq:slow_4lev} and the two-frequency solution in Eq.~\eqref{eq:offset_propagator} both exploit a time-independent rotating-frame Hamiltonian. We examine which parts of this construction survive a smooth turn-on [Fig.~\ref{fig:protocol_schematic}(a)] or a displacement within the sweep plane (Appendix~\ref{app:sugawa_fig6b}).

	The Wei--Norman theorem~\cite{WeiNorman1963,WeiNorman1964} gives a local representation of the propagator as an ordered product \(\prod_k \exp[g_k(t) X_k]\) when the generator lies in a finite-dimensional Lie algebra with basis \(\{X_k\}\). The functions \(g_k(t)\) satisfy coupled first-order differential equations. Within each two-level sector we obtain a scalar Riccati equation directly from the ratio of the two amplitudes.

	\subsection{Decoupled scalar Riccati equations on variable-rate and in-plane-offset circles}
	\label{app:scalar_riccati}

	Consider an offset circular path with fixed radius \(r\), constant perpendicular component \(m\), and arbitrary time-dependent angular velocity \(u(t)=\dot\phi(t)\). Applying the same rotating-frame transformation \(U(t)=\exp[-i\phi(t)G/2]\) with \(G=-iD_aD_b\) gives
	\begin{equation}
	 H_{\rm rot}(t)=-\frac{\hbar}{2}\bigl[rD_a+mD_c+u(t)G\bigr].
	\end{equation}
	Because the involution \(D_cG\) commutes with \(D_a\), \(D_c\), and \(G\) for all \(t\), the four-dimensional Hilbert space still splits exactly into two uncoupled two-dimensional sectors \(s=\pm 1\) projected by \(\mathcal P_s=(I_4+sD_cG)/2\). Within each sector, \(G\mathcal P_s=sD_c\mathcal P_s\), so the dynamics is generated by an \(\mathfrak{su}(2)\) subalgebra with effective two-level Hamiltonian
	\begin{equation}
	 H_s(t)=-\frac{\hbar}{2}\Bigl[rD_a+\bigl(m+s u(t)\bigr)D_c\Bigr],
	\end{equation}
	instantaneous gap \(\hbar\Omega_s(t)\), with \(\Omega_s(t)=\sqrt{r^2+[m+s u(t)]^2}\), and tilt angle \(\beta_s(t)\) defined by \(\cos\beta_s=r/\Omega_s\) and \(\sin\beta_s=[m+s u(t)]/\Omega_s\). Choose the phases of the \(D_a\) eigenstates so that \(D_c\ket{+_a}=\ket{-_a}\). Let \(\ket{\phi_{s,-}(t)}\) and \(\ket{\phi_{s,+}(t)}\) denote the instantaneous ground and excited eigenstates of \(H_s(t)\) rotated by \(\beta_s(t)/2\) from the \(D_a\) eigenbasis so that \(\partial_t\ket{\phi_{s,-}}=b_s\ket{\phi_{s,+}}\) and \(\partial_t\ket{\phi_{s,+}}=-b_s\ket{\phi_{s,-}}\), where
	\begin{equation}
	 b_s(t)=\frac{\dot\beta_s(t)}{2}=\frac{s\,r\,\dot u(t)}{2\Omega_s(t)^2}.
	\end{equation}
	Writing the sector wave function as \(\ket{\psi_s(t)}=c_{s,-}(t)\ket{\phi_{s,-}(t)}+c_{s,+}(t)\ket{\phi_{s,+}(t)}\), we define \(\zeta_s(t)=c_{s,+}(t)/c_{s,-}(t)\) wherever \(c_{s,-}(t)\ne0\). This ratio obeys the scalar Riccati equation
	\begin{equation}\label{eq:sector_riccati}
	 \dot\zeta_s(t)=-i\Omega_s(t)\,\zeta_s(t)-b_s(t)\bigl[1+\zeta_s(t)^2\bigr].
	\end{equation}
	For constant \(u\), \(b_s=0\) and \(\zeta_s(t)=e^{-i\Omega_s t}\zeta_s(0)\), consistent with Eq.~\eqref{eq:offset_propagator}. An abrupt start generally gives \(\zeta_s(0)\ne0\) in the rotating frame. For a slow ramp with \(u(0)=\dot u(0)=0\) and \(\zeta_s(0)=0\), the leading term is instead \(\zeta_s\simeq i b_s/\Omega_s\), suppressing the initial oscillation. Forces that connect sectors also require the relative phase, obtained from \(\dot c_{s,-}/c_{s,-}=i\Omega_s/2+b_s\zeta_s\).

	The same sector decomposition also covers an in-plane displacement along \(D_a\), \(H(t)=-\frac{\hbar}{2}[(r\cos ut+\delta\omega_0)D_a+r\sin(ut)D_b+mD_c]\) (Appendix~\ref{app:sugawa_fig6b}). Because both \(D_c\) and \(G=-iD_aD_b\) anticommute with \(D_a\) and \(D_b\), their product \(D_cG\) commutes with all four operators \(\{D_a,D_b,D_c,G\}\), so \(\mathcal P_s=(I_4+sD_cG)/2\) remains conserved for all \(t\). Within each sector \(s=\pm 1\), \((D_a,D_b,sD_c)\) forms a standard \(\mathfrak{su}(2)\) Pauli algebra \((\sigma_x,\sigma_y,\sigma_z)\), giving the rotating-frame two-level Hamiltonian \(H_{{\rm rot},s}(t)=-\frac{\hbar}{2}[(r+\delta\omega_0\cos ut)\sigma_x-\delta\omega_0\sin(ut)\sigma_y+(sm+u)\sigma_z]\). Let \(c_{s,\uparrow}\) and \(c_{s,\downarrow}\) be the rotating-frame amplitudes in the fixed \(\sigma_z\) eigenbasis with eigenvalues \(+1\) and \(-1\), respectively. Wherever \(c_{s,\uparrow}\ne0\), their ratio \(\tilde\zeta_s=c_{s,\downarrow}/c_{s,\uparrow}\) obeys
	\begin{equation}\label{eq:inplane_riccati}
	 i\dot{\tilde\zeta}_s = (sm+u)\tilde\zeta_s - \frac{r+\delta\omega_0 e^{-iut}}{2} + \frac{r+\delta\omega_0 e^{iut}}{2}\,\tilde\zeta_s^2.
	\end{equation}
	At \(\delta=0\) the coefficients are constant and we recover the elementary solution of Sec.~\ref{sec:offset_circle}. For the in-plane displacement at \(\delta\ne0\), we integrate the equivalent Bloch equation numerically in Appendix~\ref{app:sugawa_fig6b}.

	\subsection{\texorpdfstring{\(2\times 2\)}{2x2} matrix Riccati equation for general five-dimensional paths}
	\label{app:matrix_riccati}

	For a general path \(\mathbf q(t)\) in five dimensions, \(D_cG\) need not be conserved and the two sectors can couple. Let \(V(t)=[V_-(t),\,V_+(t)]\) be a \(4\times 4\) unitary frame whose \(4\times 2\) blocks \(V_-(t)\) and \(V_+(t)\) span the instantaneous ground and excited doublets of \(H(\mathbf q(t))\) with instantaneous gap \(\hbar\Omega(t)=\hbar|\mathbf q(t)|\). Expanding a time-evolved doublet of states as \(\Psi(t)=V_-(t)C_-(t)+V_+(t)C_+(t)\), where \(C_\pm(t)\) are \(2\times 2\) amplitude matrices, casts the Schrödinger equation into the block form
	\begin{equation}
	 i\frac{d}{dt}
	 \begin{pmatrix} C_- \\ C_+ \end{pmatrix}
	 =
	 \begin{pmatrix}
	  -\frac{\Omega}{2}I_2 - A_{--} & -A_{-+} \\
	  -A_{+-} & \frac{\Omega}{2}I_2 - A_{++}
	 \end{pmatrix}
	 \begin{pmatrix} C_- \\ C_+ \end{pmatrix},
	\end{equation}
	with \(2\times 2\) connection and interdoublet coupling matrices \(A_{\alpha\beta}(t)=iV_\alpha^\dagger(t)\dot V_\beta(t)\) (\(\alpha,\beta\in\{-,+\}\)). Where \(C_-\) is invertible, the mixing matrix \(Z=C_+ C_-^{-1}\) obeys the \(2\times 2\) matrix Riccati equation
	\begin{equation}\label{eq:matrix_riccati}
	 i\dot Z = \Omega(t)\,Z - A_{++}Z + Z A_{--} - A_{+-} + Z A_{-+} Z.
	\end{equation}
	For evolution from the ground doublet with conserved \(D_cG\), one can choose both instantaneous doublet frames in the \(s=\pm1\) sector basis, so all blocks \(A_{\alpha\beta}\) are diagonal. The matrix equation then splits into two scalar equations. In each decoupled sector, Eq.~\eqref{eq:sector_riccati} uses the instantaneous eigenbasis of the rotating-frame Hamiltonian, whereas Eq.~\eqref{eq:inplane_riccati} uses the fixed \(\sigma_z\) basis.

	\section{Hall response along the experimental meridian}
	\label{app:sugawa_fig6b}

	To compare protocols at the same minimum gap, we follow the meridian used in Fig.~6B of Ref.~\cite{Seiji2018}. The displacement \(q_{\rm offset}=\delta\omega_0\) lies along the initial coupling direction \(\hat{\mathbf q}_0=\mathbf q_0/|\mathbf q_0|\), represented by \(D_a\). We write \(\omega_0\) for the radius \(q_0\) of Ref.~\cite{Seiji2018} and \(T=T_{\rm full}=2\pi/v\) for the full period, twice the measurement time. For sweep direction \(\sigma=\pm1\) and \(\varphi=vt\in[0,\pi]\), Eq.~(S.21) of that reference gives the path
	\begin{equation}
	  H_{\eta,\sigma}(\varphi)=-\frac{\hbar\omega_0}{2}
	  \big[(\delta+\cos\varphi)D_a+\sigma\sin\varphi\,D_{b,\eta}\big],
	  \label{eq:experimental_meridian}
	\end{equation}
	where \(\eta=+1\) denotes the ground doublet and uses \(D_{b,+}=D_b\) (a \(\phi_1\) sweep). The excited doublet \(\eta=-1\) uses \(D_{b,-}=D_b'\) (a \(\phi_2\) sweep). Both start in the \(D_a=\eta\) eigenspace since the initial field lies along \((1+\delta)D_a\) and \(\delta\geq0\). The gap is \(\hbar\omega_0 R_\varphi\), where \(R_\varphi^2=1+2\delta\cos\varphi+\delta^2\). It closes at the end of the half-circle for \(\delta=1\).

	For each path, \(G_\eta=-iD_aD_{b,\eta}\) and \(S_\eta=\Gamma_4 G_\eta\). The latter commutes with the Hamiltonian, so in its \(s=\pm1\) eigenspace the Pauli axes are \((D_{b,\eta},G_\eta,D_a)\) and \(\Gamma_4=sG_\eta\). Set \(\varepsilon=v/\omega_0\). For the positive sweep, let \(\mathbf n\) be the Bloch vector evolved from \(+\hat{\mathbf z}\) in either sector. In these axes, Eq.~\eqref{eq:inplane_riccati} is equivalent to the Bloch equation
	\begin{equation}
	  \varepsilon\frac{d\mathbf n}{d\varphi}=-\mathbf b(\varphi)\times\mathbf n,
	  \quad
	  \mathbf b(\varphi)=(\sin\varphi,0,\delta+\cos\varphi),
	  \quad
	  \mathbf n(0)=\hat{\mathbf z}.
	  \label{eq:meridian_bloch}
	\end{equation}
	Starting from \(\eta=-1\) reverses \(\mathbf n\), and reversing the sweep changes the sign of the \(G_\eta\) expectation. Thus the odd readout of \(\Gamma_4\) is \(\eta s n_y\) in sector \(s\). The Cartesian force is \(\Gamma_4/2\) and the magnitude of the Cartesian ramp velocity is \(\omega_0 v\). Dividing the odd force by this velocity gives the orthonormal-frame curvature estimator \(\widehat{\mathcal F}_\eta\), with \(\omega_0^2\widehat{\mathcal F}_\eta=\eta n_y S_\eta/(2\varepsilon)\) on the measured meridian.

	To estimate the first Chern number, we integrate the trace of this response over the two-sphere \(S^2_\eta\) generated by revolving the corresponding meridian about \(\hat{\mathbf q}_0\)~\cite{Seiji2018}. The two eigenvalues \(s=\pm1\) of \(S_\eta\) in the starting doublet cancel pointwise, and the azimuthal rotation preserves the trace. Thus the finite-rate estimate is
	\begin{equation*}
	  \widehat C_{1,\eta}^{\rm mer}(\delta,v)
	  =\frac{1}{2\pi}\int_{S^2_\eta}\operatorname{tr}\bigl(\widehat{\mathcal F}_\eta\bigr)\,dS
	  =0 .
	\end{equation*}
	Both doublets therefore yield the same zero curve as the perpendicular-offset protocol in Fig.~\ref{fig:sugawa_transition}(b), including at \(\delta=1\).

	The companion curvature in Eq.~(S.21) is evaluated at the centered reference point \(\mathbf q_0\). In units of \(1/\omega_0^2\), Eq.~\eqref{eq:cartesian_monopole} gives \(S_\eta/2\) in the corresponding doublet for \(\mathcal F_{\hat\theta_2\hat\phi_2}\) (\(\eta=+1\)) or \(\mathcal F_{\hat\phi_1\hat\theta_2}\) (\(\eta=-1\)). Contracting the two matrices with the factor \(3/2\) and the weight of Eq.~(S.21) gives
	\begin{equation}
	  \widehat C_{2,\eta}^{\rm mer}(\delta,v)=
	  \eta\,\frac{3}{4}\int_0^\pi
	  \frac{\sin^3\varphi}{R_\varphi^2}\,
	  \frac{n_y(\varphi)}{\varepsilon}\,d\varphi .
	  \label{eq:meridian_c2}
	\end{equation}
	For fixed \(\delta\ne1\), Eq.~\eqref{eq:meridian_bloch} gives \(n_y/\varepsilon=(b_z n_x'-b_x n_z')/R_\varphi^2\), where primes denote derivatives with respect to \(\varphi\). Integrating by parts in Eq.~\eqref{eq:meridian_c2} removes the derivatives of \(\mathbf n\) without a boundary term. The gap stays open, so \(\mathbf n\to\mathbf b/R_\varphi\) uniformly as \(\varepsilon\to0\). Integrating back gives the limiting integrand with \(n_y/\varepsilon\) replaced by \((1+\delta\cos\varphi)/R_\varphi^3\), recovering the geometric density in Eq.~\eqref{eq:detuned_chern_density} for \(c=\cos\varphi\).

	For \(\delta=0\), the propagator of Eq.~\eqref{eq:G_solution} gives \(n_y/\varepsilon=[1-\cos(\sqrt{1+\varepsilon^2}\,\varphi/\varepsilon)]/(1+\varepsilon^2)\), which enters Eq.~\eqref{eq:meridian_c2} with its meridian weight. At \(\delta=1\) the Bloch equation stays regular and the weight \(\sin^3\varphi/R_\varphi^2\) vanishes linearly at \(\varphi=\pi\).

\begin{figure}[!htb]
	  \centering
	  \includegraphics[width=\columnwidth]{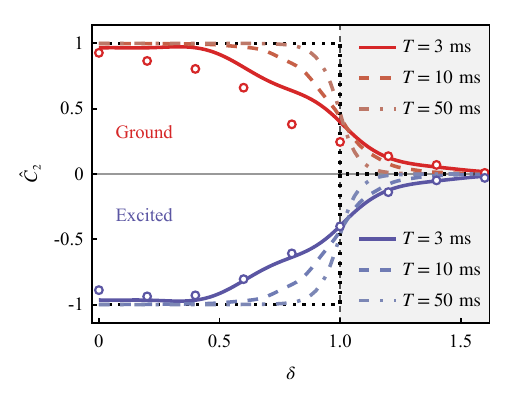}
	  \caption{Estimates of the second Chern number for the experimental meridian sweeps. Curves give Eq.~\eqref{eq:meridian_c2} for the ground (red) and excited (blue-violet) doublets at the same periods and coupling as in Fig.~\ref{fig:sugawa_transition}(a). Open circles are the experimental central values at \(T=3\,{\rm ms}\) from Database S1 of Ref.~\cite{Seiji2018}. Dotted lines show the geometric step, and shading marks \(\delta>1\).}
	  \label{fig:sugawa_fig6b_reproduction}
	\end{figure}

	Numerical integration of Eqs.~\eqref{eq:meridian_bloch} and~\eqref{eq:meridian_c2} reproduces the calculated curves of Sugawa \textit{et al.} for both doublets [Fig.~6B and Database S1 of Ref.~\cite{Seiji2018}]. The open circles in Fig.~\ref{fig:sugawa_fig6b_reproduction} are the experimental measurements. The meridian and latitude estimates approach the same geometric step, but the meridian transition is broader at the speeds shown. For example, at \(T=3\,{\rm ms}\) and \(\delta=0.8\), the ground-doublet estimate is about \(0.64\) for the meridian and \(0.83\) for the latitudes [Fig.~\ref{fig:sugawa_transition}(a)].

	Both geometries have the same minimum gap, \(\hbar\omega_0|1-\delta|\). On each latitude the gap stays fixed, and Eq.~\eqref{eq:detuned_chern_readout} combines two curvature estimates measured at that gap. Along the meridian the gap decreases throughout the sweep. The force near the pole therefore depends on the preceding evolution, and Eq.~\eqref{eq:meridian_c2} combines this force with a curvature evaluated at a fixed reference point. The two measurements thus assign different contributions to the region of smallest gap.

	\FloatBarrier

	\section{Hyperspherical coordinates and transformation of non-Abelian Berry curvature}
	\label{app:coordinates}

	The angular curvature of a Yang monopole is independent of the radius of a centered sphere. To see how the inverse-square dependence emerges in Cartesian coordinates, we express the curvature in a local orthonormal frame.

	From the hyperspherical parameterization of the displaced four-sphere in Eq.~\eqref{eq:hyperspherical_map} (with \(\phi_A=\phi_1+\phi_2\) and \(\phi_B=\phi_1-\phi_2\)), setting \(\delta=0\), \(\theta_1=\pi/2\), and \(\theta_2=\pi/4\) yields the equal-phase great circle of Eq.~\eqref{eq:lab_path} for \((\phi_1,\phi_2)=(ut,0)\) and the opposite-phase great circle of Sec.~\ref{sec:atomic_readout} for \((\phi_1,\phi_2)=(0,ut)\), while the tangent vectors along increasing \(\theta_1\) and \(\theta_2\) at \(\phi_1=\phi_2=0\) are \(\omega_0 D_3\) and \(-\omega_0 D_1\), respectively. For the centered sphere (\(\delta=0\)), the Euclidean line element reads
	\begin{align}
	 ds^2 &= d\omega_0^2+\omega_0^2\,d\theta_1^2+\omega_0^2\sin^2\theta_1\,d\theta_2^2 \nonumber\\
	 &\quad+\omega_0^2\sin^2\theta_1\bigl[\sin^2\theta_2\,d(\phi_1-\phi_2)^2+\cos^2\theta_2\,d(\phi_1+\phi_2)^2\bigr].
	\end{align}
	At \(\theta_2=\pi/4\) the cross term between \(d\phi_1\) and \(d\phi_2\) vanishes, so the five hyperspherical coordinates \(\lambda^\alpha\in\{\omega_0,\theta_1,\theta_2,\phi_1,\phi_2\}\) are mutually orthogonal with Lam\'e scale factors \(h_\alpha=|\partial\mathbf q/\partial\lambda^\alpha|\) given by
	\begin{equation}\label{eq:scale_factors}
	 h_{\omega_0}=1,\quad h_{\theta_1}=\omega_0,\quad
	 h_{\theta_2}=h_{\phi_1}=h_{\phi_2}=\omega_0\sin\theta_1.
	\end{equation}

	Because the non-Abelian Berry curvature is a gauge-covariant 2-form,
	\begin{equation}
	 F=\frac{1}{2}\sum_{i,j=1}^{5}\mathcal F_{ij}^{\rm Cart}\,dq_i\wedge dq_j
	  =\frac{1}{2}\sum_{\alpha,\beta}F_{\alpha\beta}\,d\lambda^\alpha\wedge d\lambda^\beta,
	\end{equation}
	its components transform under a change of coordinates by the Jacobian pullback
	\begin{equation}\label{eq:curvature_pullback}
	 F_{\alpha\beta}=\sum_{i,j=1}^{5}
	 \frac{\partial q_i}{\partial\lambda^\alpha}
	 \frac{\partial q_j}{\partial\lambda^\beta}\,
	 \mathcal F_{ij}^{\rm Cart}.
	\end{equation}
	Wherever the curvilinear coordinates are orthogonal, projecting onto the local orthonormal tangent frame \(\hat{\mathbf e}_\alpha=h_\alpha^{-1}\partial\mathbf q/\partial\lambda^\alpha\) gives
	\begin{equation}\label{eq:orthonormal_frame}
	 \mathcal F_{\hat\alpha\hat\beta}=\frac{1}{h_\alpha h_\beta}\,F_{\alpha\beta}.
	\end{equation}

	For the four-level Hamiltonian of Eq.~\eqref{eq:H4}, writing \(\boldsymbol\Gamma=(\Gamma_1,\dots,\Gamma_5)\), the ground-doublet projector \(P(\mathbf q)=(I_4+\hat{\mathbf q}\cdot\boldsymbol\Gamma)/2\) depends only on the unit vector \(\hat{\mathbf q}=\mathbf q/|\mathbf q|\). Its Cartesian derivative is \(\partial_{q_i}P=(\Gamma_i-\hat q_i\hat{\mathbf q}\cdot\boldsymbol\Gamma)/(2|\mathbf q|)\). Using \((\hat{\mathbf q}\cdot\boldsymbol\Gamma)P=P(\hat{\mathbf q}\cdot\boldsymbol\Gamma)=P\), the \(\hat q_i\) terms drop out of \(P[\partial_{q_i}P,\partial_{q_j}P]P\), yielding the exact Cartesian curvature
	\begin{equation}\label{eq:cartesian_monopole}
	 \mathcal F_{ij}^{\rm Cart}(\mathbf q)
	 =\frac{i}{4|\mathbf q|^2}\,P[\Gamma_i,\Gamma_j]P.
	\end{equation}
	Thus the inverse-square singularity \(\mathcal F_{ij}^{\rm Cart}\propto 1/|\mathbf q|^2\) of the Yang monopole at \(\mathbf q=0\) (the five-dimensional non-Abelian analog of the \(1/r^2\) field of a Dirac monopole) is manifest in Cartesian—or local orthonormal—coordinates. Correspondingly, the 4-form density \(\operatorname{tr}(F\wedge F)\) scales as \(1/|\mathbf q|^4\), which cancels the \(|\mathbf q|^4\) area element of an enclosing four-sphere so that the second Chern number \(C_2=(8\pi^2)^{-1}\int_{S^4}\operatorname{tr}(F\wedge F)=\pm 1\) is independent of radius. In hyperspherical coordinates, by contrast, \(P(\mathbf q)\) is independent of \(\omega_0\), so the radial components vanish (\(F_{\omega_0\alpha}=0\)) and the pure angular components \(F_{\alpha\beta}\) remain finite and radius independent as \(\omega_0\to 0\). At the equatorial starting point \((\theta_1=\pi/2,\theta_2=\pi/4)\) of the centered sphere, Eq.~\eqref{eq:scale_factors} gives \(h_{\phi_2}=h_{\theta_2}=\omega_0\), and Eq.~\eqref{eq:orthonormal_frame} immediately yields \(\mathcal F_{\phi_2\theta_2}=F_{\phi_2\theta_2}/\omega_0^2=\tau_z/(2\omega_0^2)\), recovering Eq.~\eqref{eq:cartesian_scaling}.

	\section{Slow-sweep limits for latitude scans}
	\label{app:critical}

	We derive the three limits in Eq.~\eqref{eq:critical_scaling} from the same latitude integral. Set \(c=\cos\theta_1\), \(\chi=1+\delta c\), and \(x=m/q=(c+\delta)/R\). Radial projection onto the unit sphere maps \(\theta_1\) to \(\vartheta\) with \(\cos\vartheta=x\). For \(|\delta|\ne1\), pulling back the normalized angular measure \((3/4)\sin^3\vartheta\,d\vartheta\) using \(dx/dc=\chi/R^3\) gives the ground-doublet charge
	\begin{equation}
	 C_2=\int_{-1}^{1} W(c)\chi\,dc,\qquad
	 W(c)=\frac{3(1-c^2)}{4R^5}.
	 \label{eq:detuned_chern_density}
	\end{equation}
	At \(\theta_2=\pi/4\), the two geometric curvatures are \(\sin\theta_1 \chi\tau_z/(2R^3)\) and \((1-x^2)\tau_z/2\), respectively, by Eq.~\eqref{eq:cartesian_monopole}. Their product gives \(\frac32\operatorname{tr}(F_{\theta_1\phi_1}F_{\phi_2\theta_2})=W(c)\chi\sin\theta_1\), fixing the normalization in Eq.~\eqref{eq:detuned_chern_readout}.

	\subsection{Exact latitude integral}

	Let \(y=R/\varepsilon\) be the local gap in units of \(\hbar v\), and define \(S(z)=\sin(\pi z)/(\pi z)\) with \(S(0)=1\). The two precession frequencies in units of \(v\), their mean, and their half difference are
	\begin{equation}
	 k_\pm=\sqrt{1+y^2\pm 2xy},\quad
	 p=\frac{k_++k_-}{2},\quad d=\frac{k_+-k_-}{2}.
	 \label{eq:critical_modes}
	\end{equation}
	Write the \(\tau_z\) coefficients of the half-circle and full-circle responses as
	\begin{equation*}
	 \frac{\sin\theta_1}{2R^3} f_\delta(c,y),\qquad
	 \frac{1-x^2}{2}g(x,y),
	\end{equation*}
	respectively. Only these coefficients enter the trace in Eq.~\eqref{eq:detuned_chern_readout}. Using Eq.~\eqref{eq:detuned_F1_closed} for the first coefficient gives
	\begin{align}
	 \widehat C_2(\delta,v)&=\int_{-1}^1 W(c)f_\delta(c,y)g(x,y)\,dc ,
	 \label{eq:latitude_integral}\\
	 f_\delta(c,y)&=\frac12\sum_{\sigma=\pm1}
	 \frac{\chi y^2+\sigma Rcy}{k_\sigma^2}[1-S(k_\sigma)] .
	 \label{eq:latitude_f}
	\end{align}
	Here \(k_\sigma\) labels the shift \(m+\sigma v\), so \(\sigma=-s\) for the first sweep. For the second sweep, insert Eq.~\eqref{eq:offset_propagator} into Eq.~\eqref{eq:complementary} and set \(\tau=vt\). The two sectors interfere at frequencies \(p\) and \(d\). Undoing the adiabatic rotation introduces the phase \(x\tau\). The normalized \(\tau_z\) signal before averaging is
	\begin{align*}
	 \frac{y}{k_+k_-}\big[&
	 y(\cos d\tau-\cos p\tau)\cos x\tau\\
	 &+(p\sin d\tau-d\sin p\tau)\sin x\tau\big].
	\end{align*}
	The average of \(y\cos(a\tau)\cos(x\tau)+b\sin(a\tau)\sin(x\tau)\) over \(0\leq\tau\leq2\pi\) is
	\begin{equation*}
	 L(a,b)=\frac12\sum_{\sigma=\pm1}(y+\sigma b)
	 S\big(2(a-\sigma x)\big).
	\end{equation*}
	Hence
	\begin{equation}
	 g(x,y)=\frac{y}{k_+k_-}\big[L(d,p)-L(p,d)\big].
	 \label{eq:critical_g}
	\end{equation}

	\subsection{Gapped spheres}

	For fixed \(|\delta|\ne1\), \(R\geq\big|1-|\delta|\big|\), so \(y\) is uniformly large as \(\varepsilon\to0^+\). Expanding \(k_\sigma=y+\sigma x+(1-x^2)/(2y)+O(y^{-2})\) and using \(d=xy/p\) in Eqs.~\eqref{eq:latitude_f} and~\eqref{eq:critical_g} gives
	\begin{align}
	 f_\delta g&=\chi-\chi\sum_{n=1}^2\cos(n\pi x)S(ny)\nonumber\\
	 &\quad+\frac{Q_\delta(c)+P_\delta(c,y)}{y^2}+O(y^{-3}),\nonumber\\
	 Q_\delta(c)&=\chi\left[6x^2-2+
	 \frac{1-x^2}{4}\big[1-S(4x)\big]\right]-2Rcx .
	 \label{eq:gapped_expansion}
	\end{align}
	Here \(P_\delta\) contains only nonzero harmonics of \(\pi y\). The nonoscillating part of \(f_\delta\) is \(\chi+[\chi(4x^2-1)-2Rcx]/y^2\) through this order. In \(g\), the terms with \(S(2d-2x)\) and \(S(2d+2x)\) give
	\begin{equation*}
	 \frac{y L(d,p)}{k_+k_-}
	 =1+\frac{2x^2-1}{y^2}
	 +\frac{1-x^2}{4y^2}[1-S(4x)]+O(y^{-4}).
	\end{equation*}
	The two leading oscillations have different frequencies, so their product has zero mean.

	For \(\delta=0\), \(R=\chi=1\) and \(x=c\). The factors \(S(ny)\) are independent of latitude. Using \(\int_{-1}^1(1-c^2)\cos(n\pi c)\,dc=-4(-1)^n/(n\pi)^2\) for \(n=1,2\) gives the first line of Eq.~\eqref{eq:critical_scaling}.

	For fixed \(\delta\ne0\) with \(|\delta|\ne1\), \(dR/dc=\delta/R\) never vanishes. Since \(W(\pm1)=0\), integrating twice by parts makes the terms proportional to \(S(ny)\) contribute only \(O(\varepsilon^3)\). The nonzero harmonics in \(P_\delta\) also integrate to zero at order \(\varepsilon^2\). Thus
	\begin{equation}
	 \widehat C_2-C_2
	 =\varepsilon^2\int_{-1}^1\frac{W(c)Q_\delta(c)}{R^2}\,dc
	 +o(\varepsilon^2).
	 \label{eq:gapped_scaling}
	\end{equation}
	At \(\delta=0.3\) the integral is \(-\kappa\simeq-1.20646\). This expansion is nonuniform as \(\delta\to0\) or \(|\delta|\to1\).

	\subsection{Gap closing at the south pole}

	At \(\delta=1\), \(x=\cos(\theta_1/2)\), \(R=2x\), and \(\chi=2x^2\). For \(\theta_1<\pi\), the projected angle is \(\vartheta=\theta_1/2\). The geometric weight on the punctured sphere therefore satisfies
	\begin{equation}
	 \rho_0(\theta_1)=\tfrac38\sin^3(\theta_1/2),\qquad
	 \int_0^\pi \rho_0(\theta_1)\,d\theta_1=\tfrac12 .
	 \label{eq:critical_density}
	\end{equation}
	To resolve the contribution from the smallest gaps, write \(f(x,y)=f_1(2x^2-1,y)/(2x^2)\). Equation~\eqref{eq:latitude_f} gives
	\begin{equation}
	 f(x,y)=\frac12\sum_{\sigma=\pm1}
	 \left(1-\frac{1+\sigma y/x}{k_\sigma^2}\right)
	 [1-S(k_\sigma)] .
	 \label{eq:critical_f}
	\end{equation}
	Changing variables in Eq.~\eqref{eq:latitude_integral} yields the solid black curve in Fig.~\ref{fig:sugawa_transition}(c),
	\begin{equation}
	 \widehat C_2(1,v)=\frac34\int_0^1(1-x^2)f(x,y)g(x,y)\,dx,
	 \label{eq:critical_integral}
	\end{equation}
	with \(y=2x/\varepsilon\) and endpoint values taken by continuity.

	At fixed \(x>0\), both factors tend to unity as \(\varepsilon\to0^+\). This limit is nonuniform near \(x=0\). Holding \(y\) fixed instead, write \(w=\sqrt{1+y^2}\). Then \(k_\pm=w\pm xy/w+O(x^2)\). In Eq.~\eqref{eq:critical_f} the difference multiplied by \(y/x\) produces a derivative of \([1-S(w)]/w^2\). Using \(wS'(w)=\cos(\pi w)-S(w)\) gives
	\begin{align}
	 f(0,y)&=\frac{y^2}{w^2}\left[1-S(w)
	 +\frac{2+\cos(\pi w)-3S(w)}{w^2}\right],\nonumber\\
	 g(0,y)&=\frac{y^2}{w^2}[1-S(2w)] .
	 \label{eq:critical_profiles}
	\end{align}
	Define \(\mathcal D(x,y)=(1-x^2)[f(x,y)g(x,y)-1]\) for \(0\leq x\leq1\) and extend it by zero for \(x>1\). Subtracting Eq.~\eqref{eq:critical_density} from Eq.~\eqref{eq:critical_integral} yields
	\begin{equation}
	 \widehat C_2(1,v)-\tfrac12
	 =\frac{3\varepsilon}{8}\int_0^\infty
	 \mathcal D(\varepsilon y/2,y)\,dy .
	 \label{eq:critical_difference}
	\end{equation}
	Replacing the first argument by zero gives the linear term in Eq.~\eqref{eq:critical_scaling}, with
	\begin{equation}
	 A=\frac38\int_0^\infty[1-f(0,y)g(0,y)]\,dy
	 \simeq0.405833 .
	 \label{eq:critical_slope}
	\end{equation}
	For numerical integration we subtract \(S(y)+S(2y)\) from the integrand in brackets and add back its integral \(3/4\). The remainder decays as \(y^{-2}\).

	To control this replacement, use the large-\(y\) expansion of the local response at fixed \(0\leq x\leq1\). For \(x>0\), set \(c=2x^2-1\) and \(\chi=2x^2\) in Eq.~\eqref{eq:gapped_expansion}. Then \(\mathcal D=(1-x^2)(f_1g/\chi-1)\) gives
	\begin{align}
	 \mathcal D(x,y)&=-\sum_{n=1}^2 U_n(x)S(ny)
	 +\frac{Q(x)+P(x,y)}{y^2}+O(y^{-3}),\nonumber\\
	 U_n(x)&=(1-x^2)\cos(n\pi x),\nonumber\\
	 Q(x)&=(1-x^2)\left[2x^2+
	 \frac{1-x^2}{4}\big[1-S(4x)\big]\right].
	 \label{eq:critical_tail}
	\end{align}
	Here \(P\) contains only nonzero harmonics of \(\pi y\). In Eq.~\eqref{eq:critical_f}, the difference multiplying \(1/x\) is odd in \(x\) and smooth at zero. The expansion thus extends uniformly to \(x=0\) through two \(x\) derivatives.

	Set \(h=\varepsilon/2\) and extend the coefficients in Eq.~\eqref{eq:critical_tail} by zero beyond \(x=1\). Each is even and smooth near zero and vanishes at \(x=1\). For a coefficient \(a(x)\) of a nonzero harmonic, the difference between \(x=hy\) and \(x=0\) contributes integrals of the form
	\begin{equation*}
	 h^{j-1}\int_0^\infty
	 \frac{a(x)-a(0)}{x^j}e^{in\pi x/h}\,dx,
	 \qquad j=1,2,\quad n\ne0 .
	\end{equation*}
	For \(j=1\), integration by parts yields a factor \(h\) and an integrable derivative. For \(j=2\) the amplitude is already integrable. The Riemann--Lebesgue lemma thus makes both terms \(o(h)\). The bounded-\(y\) region contributes \(O(h^2)\) by evenness. The remainder in Eq.~\eqref{eq:critical_tail} contributes at most
	\begin{equation*}
	 O\!\left(\int_1^\infty \frac{\min\{h^2y^2,1\}}{y^3}\,dy\right)
	 =O\big(h^2\log(1/h)\big).
	\end{equation*}

	Only \(Q\), with \(Q(0)=0\), contributes at order \(h\) to the change in the integral in Eq.~\eqref{eq:critical_difference}. Thus
	\begin{align}
	 \widehat C_2(1,v)&=\tfrac12-A\varepsilon+B\varepsilon^2
	 +o(\varepsilon^2),\nonumber\\
	 B&=\frac{3}{16}\int_0^1\frac{Q(x)}{x^2}\,dx
	 \simeq0.599344 .
	 \label{eq:critical_quadratic}
	\end{align}
	The positive quadratic term explains why the solid black curve in Fig.~\ref{fig:sugawa_transition}(c) rises above the dashed black line as the sweep speed increases.

	\bibliography{references}

\end{document}